\documentclass[11pt]{article}
\usepackage[T1]{fontenc}
\usepackage{lmodern}
\usepackage{microtype}
\usepackage[margin=1in]{geometry}
\usepackage{amsmath,amssymb,bm}
\usepackage{graphicx}
\usepackage[table]{xcolor}
\usepackage[round,authoryear]{natbib}
\usepackage[hidelinks]{hyperref}

\DeclareMathOperator{\VA}{VA}
\DeclareMathOperator{\FC}{FC}

\title{Additive Gaussian processes for two-way functional ANOVA: Application to a mineral flotation experiment}

\author{%
Gabriel Riutort-Mayol\textsuperscript{1} \and
Yandira Cuvero\textsuperscript{2,3} \and
Jorge Mateu\textsuperscript{2}}
\date{}

\begin{document}
\maketitle
\begin{center}
\small
\textsuperscript{1}Department of Mathematics, Autonomous University of Madrid, Madrid, Spain\\
\textsuperscript{2}Department of Mathematics, University Jaume I, Castell\'on, Spain\\
\textsuperscript{3}Department of Mathematics, National Polytechnic School, Quito, Ecuador\\[4pt]
Correspondence: \href{mailto:gabriel.riutort@uam.es}{gabriel.riutort@uam.es},
\href{mailto:yandira.cuvero@gmail.com}{yandira.cuvero@gmail.com}
\end{center}

\begin{abstract}
Factorial experiments with functional responses require modeling treatment effects and their interactions as functions over the underlying domain. We formulate the analysis within a Bayesian two-way functional ANOVA framework based on additive Gaussian processes. Mixed-domain kernel functions for Gaussian processes combine continuous kernels over the functional input domain with categorical kernels representing the experimental factor levels, allowing the functional response to be decomposed into main and interaction effects under appropriate identifiability constraints. As a methodological extension, we generalize standard categorical kernel functions to accommodate dependence between factor levels when appropriate. The framework is motivated by a mineral flotation experiment coming from an engineering process of copper sulfide ores providing bubbles of mineral particles. Bubbles and their sizes are interpreted here as replicated marked spatial point patterns. In this application, the modeled response and corresponding factorial effects are further decomposed into spatial and bubble-size contributions, allowing treatment-related changes to be attributed to these two components. The analysis reveals a clear effect of frother concentration and negative interactions with increased airflow at the highest frother concentration, with treatment-related variation primarily associated with bubble size rather than spatial location.
\end{abstract}


\section{Introduction}\label{sec_intro}
Froth flotation is one of the principal concentration techniques used in the processing of copper sulfide ores. During flotation, finely ground ore is mixed with water and chemical reagents to form a pulp, into which air is dispersed to generate bubbles. Hydrophobic mineral particles attach preferentially to bubble surfaces and are transported towards the froth phase, where the valuable mineral is recovered \citep{schlesinger2011extractive}. The characteristics of the bubble population therefore play an important role in flotation performance. In particular, bubble size influences the available gas-liquid interfacial area, particle-bubble collision and attachment, gas holdup, and ultimately mineral recovery. Consequently, considerable attention has been devoted to the experimental characterization of bubble size distributions \citep{gomez2007gas,miskovic2012comparison,kracht2013stochastic}.

Bubble populations are commonly characterized from digital images, including through stochastic-geometry approaches that provide quantitative descriptions of bubble size and related properties \citep{emery2012using,kracht2013stochastic}. However, comparatively less attention has been given to their spatial organization. Some approaches rely on complete spatial randomness, whereby bubble locations are assumed to be independent and uniformly distributed over the observation region. This assumption may be restrictive in flotation systems, where bubble generation, transport, interaction, and coalescence can induce spatial structure. Characterizing the spatial distribution of bubbles may therefore provide information complementary to conventional bubble-size measurements and help to understand how operating conditions modify the bubble population.

Among the operating variables affecting bubble characteristics, frother concentration (FC) and volumetric airflow rate (VA) are particularly relevant. Airflow controls the amount of gas introduced into the flotation cell and influences bubble generation and dispersion, whereas frother concentration affects interfacial properties and hence bubble size, stability, coalescence, and persistence \citep{cho2002effect,gomez2016bubble}. The experiment motivating this work investigates their main and interaction effects through a two-way factorial design. High-resolution images of the bubble population were obtained under different combinations of FC and VA, resulting in $54$ images containing $8 385$ bubbles, with six replicates for each treatment combination. Since bubble centroids define spatial locations and bubble sizes constitute associated marks, each image can naturally be represented as a realization of a marked spatial point pattern.

This setting poses a particular statistical problem: the experimental response is not a scalar quantity but a spatial point pattern whose structure may vary across treatment conditions. Spatial point processes are commonly characterized through their intensity function, which describes the expected number of events per unit area and may vary across the observation region. Log-Gaussian Cox processes (LGCPs) provide a flexible framework for representing such spatial heterogeneity by modeling the logarithm of the intensity through a latent Gaussian process (GP) or Gaussian random field \citep{moller2003statistical,diggle2013spatial}. General treatments of spatial and marked point processes can be found in \citet{daley2008introduction}, \citet{illian2008statistical}, \citet{baddeley2007spatial}, and \citet{gelfand2018bayesian}. Motivated by this representation, we characterize the observed point patterns through spatially discretized counts, whose expected values are related to the underlying point process intensity. In the present experiment, this intensity-related response may itself vary with the controlled experimental conditions. The statistical objective is therefore to distinguish systematic functional variation associated with the factorial design from underlying spatial variation in the bubble patterns.

The same flotation experiment was previously analyzed by \citet{gonzalez2021two} using second-order $K$-functions within a two-way factorial framework under a spatial homogeneity assumption. While this approach provides information about spatial interaction, homogeneity implies a constant expected number of events across the observation window and may therefore be restrictive when the experimental factors themselves modify the spatial distribution of bubbles. Here, we instead model the intensity-related functional response, allowing the expected number of events to vary across both the observation domain and experimental conditions. Moreover, incorporating bubble size as a mark makes it possible to investigate jointly the spatial and size-related structure of the bubble population.

Functional ANOVA provides a natural framework for relating such a functional response to the experimental design. In factorial experiments with functional responses, variation can be decomposed into an overall mean function and functional main and interaction effects of the treatment factors. Gaussian processes provide a flexible probabilistic representation of these unknown functions, with covariance functions controlling smoothness and dependence over the functional domain \citep{rasmussen2006gaussian}. \citet{kaufman2010bayesian} developed a Bayesian functional ANOVA framework using GP prior distributions, in which functional factor effects are represented through GP components subject to appropriate identifiability constraints \citep{kaufman2010bayesian}. More generally, additive Gaussian processes (AGPs) provide a convenient representation of such decompositions, while covariance functions defined over continuous and categorical inputs can be combined to represent category-specific functional effects within a common probabilistic framework \citep{duvenaud2011additive,durrande2012additive}.

Building on this framework, we formulate the flotation experiment as a two-way functional ANOVA for replicated marked spatial point patterns. The intensity-related response is represented through additive GP components corresponding to the overall mean, the main effects of FC and VA, and their interaction, using mixed-domain covariance functions that combine continuous and categorical kernels. To distinguish the roles of bubble location and size, the functional response and its factorial components are further decomposed into spatial and mark contributions. Replicate-specific random effects account for variation among repeated images obtained under the same experimental conditions, while Bayesian inference provides posterior distributions for the functional treatment effects and their differences. This formulation allows the analysis to identify not only whether and where the operating conditions modify the bubble patterns, but also whether these changes are primarily associated with their spatial organization or with bubble size.

As a methodological extension of the general framework, we also generalize standard categorical covariance functions to accommodate dependence between factor levels. Standard categorical kernels commonly treat category-specific effects as independent; the proposed extension allows correlations among these functional effects to be modeled when appropriate, while retaining the identifiability constraints required for the ANOVA decomposition.

The remainder of the paper is organized as follows. Section \ref{sgp} introduces the necessary background on Gaussian processes and continuous and categorical covariance functions, including the extension to dependent factor-level effects. Section \ref{sec_anovagp} describes the two-way functional ANOVA formulation and Bayesian inference. Section \ref{sec_application} presents the analysis of the mineral flotation experiment, including the spatial and bubble-size contributions to the treatment effects. Section \ref{conclusion} concludes with a discussion of the main findings and potential extensions.

\section{Gaussian processes}\label{sgp}
A GP is a stochastic process that defines the distribution over a collection of random variables $\left\lbrace  f(\bm{x}): \bm{x} \in \mathcal{X}\right\rbrace$ with $f:{\rm I\!R}^D \to {\rm I\!R}$ a function in some input domain $\mathcal{X} \subset {\rm I\!R}^D$. For generality, we will be using a general $D$-dimensional space, noting that when using spatial point patterns $D=2$ and when using a spatial marked point pattern $D>2$, depending on the number of features represented by the marks. GPs have the defining property that the marginal distribution of any finite subset of random variables, $\left\lbrace f(\bm{x}_1), f(\bm{x}_2), \hdots, f(\bm{x}_n) \right\rbrace$, follows a multivariate Gaussian distribution \citep{neal1997monte, rasmussen2006gaussian}. In this paper, GPs will take the role of a prior distribution over function spaces for nonparametric latent functions in a Bayesian setting. Let us assume a GP prior for $f \sim \textsf{GP}(m(\bm{x}), k(\bm{x}, \bm{x}'))$, where $m: {\rm I\!R}^D\rightarrow{\rm I\!R}$ is the mean and $k: {\rm I\!R}^D\times{\rm I\!R}^D\rightarrow{\rm I\!R}$ is a positive semi-definite covariance function that defines the covariance between any two function evaluations $f(\bm{x})$ and $f(\bm{x}')$
.

Consider $\{ \bm{x}_1, \ldots, \bm{x}_n \}$ data inputs, with $\bm{x}_i \in {\rm I\!R}^D$, and let $\bm{f} = \left(f(\bm{x}_1), f(\bm{x}_2), \dots, f(\bm{x}_n)\right)^\intercal$, then the prior distribution resulting from $\bm{f}$ is a multivariate Gaussian distribution
$\bm{f} \sim \mathcal{N}(\bm{m}, \bm{K})$, where $\bm{m} = \left(m(\bm{x}_1), m(\bm{x}_2), \dots, m(\bm{x}_n)\right)^\intercal$ is the mean
and $\bm{K}$ the covariance matrix, where $K_{i, j} = k(\bm{x}_i, \bm{x}_j),\, i,j \in \{1, \dots, n\}$. The mean of the GP can be any arbitrary function of $\bm{x}$, but it is often assumed to be centered, that is, $m(\bm{x}) = 0$, and the covariance function might depend on a set of hyperparameters $\theta$, i.e. $k(\bm{x}, \bm{x}' | \theta)$. 

The covariance function defines a correlation structure which characterizes the correlations between function values at different inputs. A covariance function can be expressed as a positive semi-definite kernel function such that the Gram matrix corresponding to the covariance function is positive semi-definite~\citep{rasmussen2006gaussian}. The reader is referred to \citet{duvenaud2014automatic} and \citet{rasmussen2006gaussian} for a more in-depth description of covariance functions.

\subsection{Continuous covariance functions}
Covariance functions for continuous input variables can be stationary or non-stationary, depending on whether the covariance is invariant or not to translations. A stationary covariance function is a function of $\bm{\tau}=\bm{x}-\bm{x}' \in {\rm I\!R}^D$, such that we can write $k(\bm{x},\bm{x}') = k(\bm{\tau})$. Isotropic covariance functions are those that are a function only of the distance between observations, $k(\bm{x},\bm{x}') = k(|\bm{x}-\bm{x}'|) = k(r)$, $r\in {\rm I\!R^+}$, which means that the covariance is translation and rotation invariant. Spatially varying covariance functions~\citep{heinonen2016non,remes2017non}, dot-product (e.g., linear covariance function) and neural network covariance functions are examples of non-stationary covariance functions; we refer to \citet{paciorek2003nonstationary, schabenberger2017statistical}, for further details. 

The particular case where $\nu=\infty$ (commonly known as the squared exponential kernel) and $\nu=3/2$ are probably the most commonly used kernels for smooth functions \citep{rasmussen2006gaussian}, which are given by
$
k_{\infty}(\bm{\tau})=\sigma \exp\bigg(-\frac{1}{2} \frac{\bm{\tau}^2}{\ell^2}\bigg)
$ 
and 
$
k_{\frac{3}{2}}(\bm{\tau})=\sigma \bigg(1+\frac{\sqrt{3}\bm{\tau}}{\ell}\bigg) \exp\bigg(-\frac{\sqrt{3}\bm{\tau}}{\ell}\bigg),
$
respectively, where $\ell>0$ is known as the length-scale of the kernel and controls the degree of decay of correlation between inputs, and that ultimately determines the smoothness or non-linear effects of the function $f$. The marginal variance of the kernel is $\sigma>0$, that determines the magnitude of the variance of the function $f$. The length-scale $\ell$ and magnitude $\sigma$ are the hyperparameters $\theta$ of the kernel. Assuming the Euclidean distance between observations, $r=|\bm{x}-\bm{x}'|_{L_2}=\sqrt{\sum_{i=1}^{D}(x_i-x_i')^2}$, the kernels written above take the form:
$
k_{\infty}(|\bm{x}-\bm{x}'|_{L_2})= \sigma \exp\bigg(-\frac{1}{2} \sum_{i=1}^D\frac{(x_i-x_i')^2}{\ell_i^2}\bigg)$
and 
$
k_{\frac{3}{2}}(|\bm{x}-\bm{x}'|_{L_2})=\sigma \Bigg(1+\sqrt{\sum_{i=1}^{D}\frac{3(x_i-x_i')^2}{\ell_i^2}}\Bigg)\exp\Bigg(- \sqrt{\sum_{i=1}^{D}\frac{3(x_i-x_i')^2}{\ell_i^2}}\Bigg),
$
respectively. 

Notice that the previous expressions have been generalized to using a multidimensional length-scale $\bm{\ell}\in {\rm I\!R}^D$. The use of a multidimensional length-scale basically turns the isotropic covariance function into non-isotropic. 

\subsection{Categorical covariance functions}\label{sec_catkernels}
Categorical covariance functions are commonly constructed to encode the effects of categorical variables or groups on the functional response as static category-specific offset effects \citep{03timonen2021lgpr}. Given $c,c' \in \mathcal{C}$, where $\mathcal{C} = \{1,2,\dots,M_{\mathcal{C}}\}$ denotes a finite set of categorical levels to which the data are related with, a categorical kernel takes the form:
\begin{equation}\label{eq_kcat}
    k_{cat}(c,\,c') = \left\{\begin{aligned}
        1,&\ \ \text{if } c = c', \\
        0,&\ \ \text{if } c \neq c'.
    \end{aligned}\right.
\end{equation}
Similarly, given $d,d' \in \mathcal{D}$, where $\mathcal{D} = \{1,2,\dots,M_{\mathcal{D}}\}$ denotes a finite set of categorical levels of another categorical variable, a kernel can be constructed to model the interaction between two categorical variables by encoding the effects of combined categories in the co-interaction variables:
\begin{equation}\label{eq_kcat_int}
    k_{cat}((c,d),(c',d')) = \left\{\begin{aligned}
        1,&\ \ \text{if } c = c' \; \& \; d = d', \\
        0,&\ \ \text{if } c \neq c' \; \text{or} \; d \neq d'.
    \end{aligned}\right.
\end{equation}
To facilitate interpretation by separating the effect of categorical variables from the overall mean, the zero-sum condition of the effects of different categories of a variable can be implemented in a sum-to-zero categorical kernel (see details in Appendix~\ref{sec_A1}). When dealing with complex data sets, more than two of these categorical factors may arise. Nonetheless, for the remaining of the paper, the number of categorical factors will be taken as two.  

Those categorical kernels introduced above do not model covariance among categories of the categorical variable, that is, category-specific effects are independent of each other. As an extension considered in this work, these categorical kernels can be generalized to account for correlations between factor levels by defining the categorical kernel as follows:
\begin{equation}\label{eq_kcat_corr}
    k_{cat}(c,\,c') = \left\{\begin{aligned}
        1,&\ \ \text{if } c = c', \\
        \rho(c,c'),&\ \ \text{if } c \neq c',
    \end{aligned}\right.
\end{equation}
where $\rho(\cdot)$ is a function $\rho:\mathcal{C} \times \mathcal{C} \to {\rm I\!R}$ such that $k_{cat}(c,c')$ is a positive definite function in the domain $\mathcal{C} \times \mathcal{C}$ that generates a positive definite correlation matrix $\Theta \in {\rm I\!R}^{M_{\mathcal{C}} \times M_{\mathcal{C}}}$ between categories $\mathcal{C}$. As long as matrix $\Theta$ is positive definite, $k_{cat}$ is a valid categorical kernel for GPs that models prior correlations between categories. This can be 
generalized to the case of two crossed factors, $\mathcal{C}$ and $\mathcal{D}$, as follows
\begin{equation}\label{eq_kcat_int_corr}
    k_{cat}((c,d),(c',d')) = \left\{\begin{aligned}
        1,&\ \ \text{if } c = c' \; \& \; d = d', \\
        \rho((c,d),(c',d')),&\ \ \text{if } c \neq c' \; \text{or} \; d \neq d',
    \end{aligned}\right.
\end{equation}
where $c,c' \in \mathcal{C}$ and $d,d' \in \mathcal{D}$. They can also be defined to fulfill the zero-sum of the effects of different categories of a variable or of the co-interaction of two variables by imposing appropriate constraints (see details in Appendix~\ref{sec_A2}).

The effects of categorical variables can be modeled as category-specific deviations from the effects of a continuous kernel by the interaction of a continuous kernel with a categorical kernel by computing the Hadamard product (element-wise product) of both kernels~\citep{rasmussen2006gaussian}. For example, the product kernel between a squared exponential kernel of $\bm{x}$ and a categorical kernel of $c \in \mathcal{C}$,
\begin{equation}\label{eq_kernel_int}
    k_{\infty\times cat}((\bm{x},c),\,(\bm{x}',c')) = k_{\infty}(\bm{x},\,\bm{x}') \cdot k_{cat}(c,\,c'),
\end{equation}
will produce deviations in the effects of the continuous kernel of $\bm{x}$ as a function of the categories of $\mathcal{C}$. Product kernels can be built between any set of valid kernels, either continuous or categorical.

\subsection{Additive Gaussian processes}\label{sec_agp}
GPs can be made more flexible and interpretable by making them additive with $q$ additive kernels, such as
$$
f(\bm{x}) = f^{(1)}(\bm{x}^1) + f^{(2)}(\bm{x}^2) + \ldots + f^{(q)}(\bm{x}^q),
$$
where $\bm{x}=(\bm{x}^1 \, \cup \, \bm{x}^2 \cup \ldots \cup \, \bm{x}^q) \in \mathbb{R}^{D}$, and each $f^{(j)}(\bm{x}^j) \sim \textsf{GP}(0, k^{(j)}(\bm{x}^j,\bm{x}^{'j}|\theta^{(j)}))$, $j \in \{1, \dots, q\}$, is a separate GP with input values $\bm{x}^j \in \mathbb{R}^{D^{j}}$, with $D^j$ the dimension of the vector of input values $\bm{x}^j$, and specific hyperparameters $\theta^{(j)}$ for the kernel $k^{(j)}(\bm{x}^j, \bm{x}^{'j} |\theta^{(j)})$ ~\citep{duvenaud2011additive,durrande2012additive,03timonen2021lgpr}. Assuming the components $f^{(j)}$ are \textit{a priori} independent, by the properties of the multivariate normal distribution, the sum $f$ is also a zero-mean Gaussian process with kernel
$
k(\bm{x},\bm{x}'| \theta) = \sum_{j=1}^{q} k^{(j)}(\bm{x}^j,\bm{x}^{'j}|\theta^{(j)})),
$
where $\theta = \left(\theta^{(1)}, \theta^{(2)}, \dots, \theta^{(q)}\right)^\intercal$ is the vector with the hyperparameters of every single kernel. In order to cover most common modeling needs and properly set up an additive Gaussian process (AGP) model, it is essential to choose appropriate kernels or combination of kernels (e.g., product kernel of categorical and continuous variables) for every single GP function. 

This construction provides the basis for the mixed-domain GP components used in the functional ANOVA decomposition introduced in the next section.

\section{GP-based functional ANOVA framework}\label{sec_anovagp}
Consider two crossed categorical factors, $\mathcal{C} = \{1,2,\ldots, M_\mathcal{C}\}$ and $\mathcal{D} = \{1,2, \ldots, M_\mathcal{D}\}$, with levels denoted by $c$ and $d$, respectively. Consider a given data set $\{\bm{x}_i, c_i, d_i, y_i\}_{i=1}^n$, with level $c_i \in \mathcal{C}$, level $d_i \in \mathcal{D}$, and response variable $y_i$ modeled conditionally as $p(y_i|f(\bm{x}_i,c_i,d_i),\phi)$. Here, $p$ is some parametric distribution with parameters $f$ and $\phi$, and $f$ is an unknown function with an AGP prior, which depends on a continuous input vector $\bm{x}_i \in \mathbb{R}^D$ and levels $(c_i, d_i)$ at the $i$-th observation.

Considering a two-way ANOVA model structure, the latent function $f$ is split into main and interaction effects of the two crossed factors, as follows:
\begin{equation}\label{eq:401}
    f(\bm{x}_i,c_i,d_i) = \mu(\bm{x}_i) + \alpha(\bm{x}_i,c_i) + \beta(\bm{x}_i,d_i) + (\alpha\beta)(\bm{x}_i,c_i,d_i),
\end{equation}
where $\mu(\bm{x}_i)$ is an overall mean function, $\alpha(\bm{x}_i,c_i)$ is the main effect function of level $c_i$, $\beta(\bm{x}_i,d_i)$ is the main effect function of level $d_i$, and $(\alpha\beta)(\bm{x}_i,c_i,d_i)$ is the interaction effect function of combined levels $c_i$ and $d_i$, at observation $i$. In ANOVA models, we need to impose sum-to-zero constraints
\begin{equation}
    \sum_{c_i \in \mathcal{C}}\alpha(\bm{x}_i,c_i) = 0, \; \sum_{d_i \in \mathcal{D}} \beta(\bm{x}_i,d_i) = 0, 
\end{equation}    
\begin{equation}
    \sum_{c_i \in \mathcal{C}} \alpha\beta(\bm{x}_i,c_i,d_i) = 0, \; \sum_{d_i \in \mathcal{D}} \alpha\beta(\bm{x}_i,c_i,d_i) = 0,
\end{equation}
or level-specific constraints
\begin{equation}\label{eq_level_constr}
    \alpha(\bm{x}_i,\varsigma) = 0, \; \beta(\bm{x}_i,\delta) = 0, \; \alpha\beta(\bm{x}_i,\varsigma,d_i) = 0, \; \alpha\beta(\bm{x}_i,c_i,\delta) = 0,
\end{equation}
for model identifiability, where $\varsigma\in\mathcal{C}$ and $\delta\in\mathcal{D}$ are specific levels of factors $\mathcal{C}$ and $\mathcal{D}$, on functions $\alpha$, $\beta$, and $(\alpha\beta)$.

Note that the GP ANOVA model is a special case within the broader AGP framework. Thus, $\mu(\bm{x})$ is a GP with a continuous kernel function of $\bm{x}$ and hyperparameters $\theta^{(\mu)}$,
\begin{equation*}
    \mu(\bm{x}) \sim \textsf{GP}(0, k^{(\mu)}(\bm{x},\bm{x}'|\theta^{(\mu)})).
\end{equation*}
The factor function $\alpha(\bm{x},c)$ is a GP with a kernel function which is the element-wise product of a continuous kernel of $\bm{x}$ with parameters $\theta^{(\alpha)}$ and a categorical kernel of $c \in \mathcal{C}$,
\begin{equation*}
    \alpha(\bm{x},c) \sim \textsf{GP}(0, k^{(\alpha)}(\bm{x},\bm{x}'|\theta^{(\alpha)}) \cdot k_{cat}(c,c')).
\end{equation*}
Also, factor function $\beta(\bm{x},d)$ is a GP with a kernel function which is the element-wise product of a continuous kernel of $\bm{x}$ with parameters $\theta^{(\beta)}$ and a categorical kernel of $d \in \mathcal{D}$,
\begin{equation*}
    \beta(\bm{x},d) \sim \textsf{GP}(0, k^{(\beta)}(\bm{x},\bm{x}'|\theta^{(\beta)}) \cdot k_{cat}(d,d')),
\end{equation*}
Finally, the interaction factor $(\alpha\beta)(\bm{x},c,d)$ is a GP with a kernel function which is the element-wise product of a continuous kernel of $\bm{x}$ with parameters $\theta^{(\alpha\beta)}$ and a categorical kernel of the level combination $(c,d) \in \mathcal{C} \times \mathcal{D}$,
\begin{equation*}
    (\alpha\beta)(\bm{x},c,d) \sim \textsf{GP}(0, k^{(\alpha\beta)}(\bm{x},\bm{x}'|\theta^{(\alpha\beta)}) \cdot k_{cat}((c,d),(c',d')).
\end{equation*}
Using sum-to-zero categorical kernels as defined in Equations~\eqref{eq_kzs} and \eqref{eq_kzs_int} in the Appendix, for uncorrelated category effects, or Equations~\eqref{eq_kcat_corr} and \eqref{eq_kcat_int_corr} with constraints in Equations~\eqref{eq_kcat_corr_const} and \eqref{eq_kcat_int_corr_const} (again in the Appendix), for correlated category effects, constraints for GP ANOVA model identifiability are implicitly implemented. However, if using categorical kernels as defined in Equations~\eqref{eq_kcat} and \eqref{eq_kcat_int} or Equations~\eqref{eq_kcat_corr} and \eqref{eq_kcat_int_corr}, instead, those have to be re-defined to encode a level-specific constraint, such as
\begin{align}\label{eq_kcat2}
    k_{cat}(c,c') &= \left\{\begin{aligned}
        1,&\ \quad \text{if } c = c' \neq \varsigma, \\
        0,&\ \quad \text{if } c = \varsigma \ \text{or} \ c' = \varsigma, \\
        \rho(c,c'),&\ \quad \text{if } c \neq c' \ \& \  (c \neq \varsigma \ \text{or} \ c' \neq \varsigma),
    \end{aligned}\right.
\end{align}
\begin{align}\label{eq_kcat3}
    k_{cat}((c,d),(c',d')) &= \left\{\begin{aligned}
        1,&\ \quad \text{if } (c,d) = (c',d') \neq (\varsigma, \delta), \\
        0,&\ \quad \text{if } (c = \varsigma \ \& \ d= \delta) \ \text{or} \\
        & \ (c' = \varsigma \ \& \ d'= \delta) , \\
        \rho((c,d),(c',d')),&\ \quad c \neq c' \neq \varsigma \ \text{or} \ d \neq d' \neq \delta,
    \end{aligned}\right.
\end{align}
with $\varsigma\in\mathcal{C}$ and $\delta\in\mathcal{D}$ one of the $M_{\mathcal{C}}$ and $M_{\mathcal{D}}$ levels of the categorical covariates $\mathcal{C}$ and $\mathcal{D}$, respectively, and where $\rho(c,c')=0$ and $\rho((c,d),(c',d'))=0$ if independence between group effects is considered, or $\rho(c,c'):\mathcal{C} \times \mathcal{C} \to {\rm I\!R}$ and $\rho((c,d),(c',d')):(\mathcal{C} \times \mathcal{C}) \times (\mathcal{D} \times \mathcal{D}) \to {\rm I\!R}$ are positive definite covariance functions to handle dependence between groups, as commented in previous Section~\ref{sec_catkernels}. It is straightforward to prove that the kernels in \eqref{eq_kcat2} and \eqref{eq_kcat3} generate positive definite correlation matrices, as they are the result of the element-wise multiplication of kernels in \eqref{eq_kcat} and \eqref{eq_kcat_int} or in \eqref{eq_kcat_corr} and \eqref{eq_kcat_int_corr}, which are indeed positive definite, by matrices
\begin{align}
    &\left\{\begin{aligned}
        0,&\ \quad \text{if } c = \varsigma \ \text{or} \ c' = \varsigma, \\
        1,&\ \quad \text{otherwise},
    \end{aligned}\right.
\end{align}
and
\begin{align}
    &\left\{\begin{aligned}
       0,&\ \quad \text{if } (c = \varsigma \ \& \ d= \delta) \ \text{or} \ (c' = \varsigma \ \& \ d'= \delta) , \\
        1,&\ \quad \text{otherwise},
    \end{aligned}\right.
\end{align}
respectively, which are also positive definite matrices.

The AGP model structure of function $f$ allows us to formulate the GP ANOVA model in a more compact way, as seen in Section~\ref{sec_agp},
\begin{align}\label{eq:403}
\begin{split}
    f(\bm{x}) \sim& \; \textsf{GP}(0, k^f(\bm{x},\bm{x}'|\theta)), \\%[1mm]
    k^f(\bm{x},\bm{x}'| \theta) =& \; k^{(\mu)}(\bm{x}^{(\mu)},\bm{x}'^{(\mu)}|\theta^{(\mu)}) 
    + k^{(\alpha)}(\bm{x}^{(\alpha)},\bm{x}'^{(\alpha)}|\theta^{(\alpha)}) \cdot k_{cat}(c,c') \\ 
    &+ k^{(\beta)}(\bm{x}^{(\beta)},\bm{x}'^{(\beta)}|\theta^{(\beta)}) \cdot k_{cat}(d,d') \\
    &+ k^{(\alpha\beta)}(\bm{x}^{(\alpha\beta)},\bm{x}'^{(\alpha\beta)}|\theta^{(\alpha\beta)}) \cdot k_{cat}((c,d),(c',d'),
\end{split}
\end{align}
where $\bm{x}=(\bm{x}^{(\mu)} \, \cup \, \bm{x}^{(\alpha)} \, \cup \, \bm{x}^{(\beta)} \, \cup \, \bm{x}^{(\alpha\beta)})$ and $\theta = \left(\theta^{(\mu)}, \theta^{(\alpha)},\theta^{(\beta)},\theta^{(\alpha\beta)}\right)^\intercal$.

\subsection{Model inference}\label{se_model_inference}
The likelihood function of the observations $\bm{y}=\{y_i\}_{i=1}^n$ given the latent function
$
f(\bm{x}_i,c_i,d_i) = \mu(\bm{x}_i)+\alpha(\bm{x}_i,c_i)+\beta(\bm{x}_i,d_i)+(\alpha\beta)(\bm{x}_i,c_i,d_i)
$
and parameter $\phi$, is of the form: 
\begin{align*}
p(\bm{y}|\bm{f},\phi) 
&= \prod_i p\big(y_i|\exp(f(\bm{x}_i,c_i,d_i)),\phi \big) \\
&= \prod_i p\big(y_i|\mu(\bm{x}_i),\alpha(\bm{x}_i,c_i),\beta(\bm{x}_i,d_i),(\alpha\beta)(\bm{x}_i,c_i,d_i),\phi \big),
\end{align*}
where $p$ is some parametric distribution with parameters $f(\bm{x}_i,c_i,d_i)$ and $\phi$. For count responses, a Poisson likelihood with a log link provides a natural specification, so that $\exp(f(\bm{x}_i,c_i,d_i))$ represents the conditional expected count. We follow Bayesian inference over the posterior distribution of parameters and hyperparameters given the data, which is proportional to the likelihood and priors, assuming independent priors among the effects:
\begin{align*}
&p(\bm{f},\phi | \bm{y}) 
=  p(\bm{y}|\bm{f},\phi) p(\bm{f})  p(\phi) \\
&= p(\bm{y}|\bm{f},\phi) p(\bm{\mu})  p(\bm{\alpha})  p(\bm{\beta}) p(\bm{\alpha\beta}) p(\phi) \\
&= \prod_i p\big(y_i|\mu(\bm{x}_i),\alpha(\bm{x}_i,c_i),\beta(\bm{x}_i,d_i),(\alpha\beta)(\bm{x}_i,c_i,d_i),\phi\big) \\ 
&\times \prod_i p\big(\mu(\bm{x}_i,c_i)|\theta^{(\mu)}\big)   \prod_i p\big(\alpha(\bm{x}_i,c_i)|\theta^{(\alpha)}\big) \\ 
 &\times  \prod_i p\big(\beta(\bm{x}_i,d_i)|\theta^{(\beta)}\big) \times \prod_i p\big((\alpha\beta)(\bm{x}_i,c_i,d_i)|\theta^{(\alpha\beta)}\big) \\
 & \times p\big(\theta^{(\mu)}\big)  \times  p\big(\theta^{(\alpha)}\big) \times  p\big(\theta^{(\beta)}\big) 
 p\big(\theta^{(\alpha\beta)}\big) \times  p\big(\phi\big),
\end{align*}
where $p(\bm{y}|\bm{f},\phi) = \prod_i p\big(y_i|\mu(\bm{x}_i),\alpha(\bm{x}_i,c_i),\beta(\bm{x}_i,d_i),(\alpha\beta)(\bm{x}_i,c_i,d_i),\phi\big)$ is the likelihood function and $p(\bm{\mu}) = \prod_i p\big(\mu(\bm{x}_i)|\theta^{(\mu)}\big)$, $p(\bm{\alpha}) = \prod_i p\big(\alpha(\bm{x}_i,c_i)|\theta^{(\alpha)}\big)$, $p(\bm{\beta}) = \prod_i p\big(\beta(\bm{x}_i,d_i)|\theta^{(\beta)}\big)$, and $p\big((\bm{\alpha\beta})\big) = \prod_i p\big((\alpha\beta)(\bm{x}_i,c_i,d_i)|\theta^{(\alpha\beta)}\big)$ are the GP prior distributions for functional parameters $\mu(\bm{x}_i)$, $\alpha(\bm{x}_i,c_i)$, $\beta(\bm{x}_i,d_i)$ $(\alpha\beta)(\bm{x}_i,c_i,d_i)$, respectively, with hyper-prior distributions $p(\theta^{(\mu)})$, $p(\theta^{(\alpha)})$, $p(\theta^{(\beta)})$ and $p(\theta^{(\alpha\beta)})$ for hyper-parameters $\theta^{(\mu)}$, $\theta^{(\alpha)}$, $\theta^{(\beta)}$ and $\theta^{(\alpha\beta)}$, respectively. $p(\phi)$ is the hyper-prior distribution for hyperparameter $\phi$.

Marginal posterior probability distributions of parameters of interest, $\,p(\mu(\bm{x}_i)),\,$ $p(\alpha(\bm{x}_i,c_i))$, $p(\beta(\bm{x}_i,d_i))$, and $p((\alpha\beta)(\bm{x}_i,c_i,d_i))$ are in general not available in closed form. Hence, simulation methods and distributional~\citep{gelman2013bayesian} or numerical~\citep{rue2009aproximate,gomez2020bayesian} approximation methods must be used for estimation. Simulation methods based on Markov chain Monte Carlo (MCMC)~\citep{brooks2011handbook}, and more recently the Hamiltonian Monte Carlo (HMC)~\citep{neal2011mcmc}, are general sampling methods to obtain samples from the joint and marginal posterior distributions.  

 \subsection{Between-group differences evaluation}\label{se_bt}
Magnitude and uncertainty of the main effect functions $\alpha(\bm{x}_i,c_i)$ and $\beta(\bm{x}_i,d_i)$ and of the interaction effect function $(\alpha\beta)(\bm{x}_i, c_i,d_i)$  
for all categories $c_i \in \mathcal{C}$, $d_i \in \mathcal{D}$, and crossed categories $(c_i,d_i) \in \mathcal{C} \times \mathcal{D}$, are given by their marginal posterior distributions $p(\alpha(\bm{x}_i,c_i))$, $p(\beta(\bm{x}_i,d_i))$, and $p((\alpha\beta)(\bm{x}_i,c_i,d_i))$, respectively. Credibility of $\alpha(\bm{x}_i,c_i)$, $\beta(\bm{x}_i,d_i)$, and $(\alpha\beta)(\bm{x}_i, c_i, d_i)$ can be determined by evaluating whether their accumulated probabilities $F(\cdot)$ of being less than or greater than zero are lower than a probability threshold $\eta > 0$:
\begin{equation}\label{eq_significance}
\begin{cases}
\eta > F\big(\alpha(\bm{x}_i,c_i) = 0\big) > 1-\eta, \qquad 
& \forall c_i \in \mathcal{C},\\
\eta > F\big(\beta(\bm{x}_i,c_i) = 0\big) > 1-\eta, \qquad & \forall d_i \in \mathcal{D},\\
\eta > F\big((\alpha\beta)(\bm{x}_i,c_i,d_i) = 0\big) > 1-\eta, \qquad & \forall (c_i,d_i) \in \mathcal{C} \times \mathcal{D},
\end{cases}
\end{equation}
where common values for $\eta$, such as $0.05$ or $0.10$, are used to assess the credibility of parameters. To clarify the notation used, note that $\eta > F(\alpha =  0)  > 1 - \eta$ is equivalent to saying $F(\alpha =  0) < \eta$ or $F(\alpha =  0)  > 1 - \eta$, so that if $F(\alpha =  0) < \eta$ is satisfied, then $\alpha$ is credibly positive and when $F(\alpha =  0)  > 1 - \eta$ then $\alpha$ is credibly negative.

Similarly, differences of model components $\alpha(\bm{x}_i,c_i)$, $\beta(\bm{x}_i,d_i)$, and $(\alpha\beta)(\bm{x}_i,c_i,d_i)$ between categories $c_i \in \mathcal{C}$, $d_i \in \mathcal{D}$, and $(c_i,d_i) \in \mathcal{C} \times \mathcal{D}$, respectively, can be determined and their credibility assessed by evaluating the difference in their marginal posterior distributions:
\begin{equation}\label{eq_significance2}
\begin{cases}
\eta > F\big(\alpha(\bm{x}_i,\varsigma) - \alpha(\bm{x}_i,\varsigma') = 0\big) > 1-\eta, 
\hspace{1.1cm} \forall \varsigma,\varsigma' \in \mathcal{C}, \\
\eta > F\big(\beta(\bm{x}_i,\delta) - \beta(\bm{x}_i,\delta') = 0\big)   > 1-\eta, 
\hspace{1cm}\forall \delta,\delta' \in \mathcal{D}, \\
\eta > F\big((\alpha\beta)(\bm{x}_i,\varsigma,\delta) - (\alpha\beta)(\bm{x}_i,\varsigma',\delta') = 0 \big) > 1-\eta,\\
\hspace{5cm} \forall (\varsigma,\delta),(\varsigma',\delta') \in \mathcal{C} \times \mathcal{D}.
\end{cases}
\end{equation}

\section{Analysis of bubbles from a mineral flotation process}\label{sec_application}

A mineral flotation process allows separating particles from non-metallic gangue particles. The comminuted material is deposited in reactors (flotation cells) forming a pulp with water and some reagents. The recovered mineral particles attach to the bubbles rise to the surface where they form a blanket of froth containing the mineral. Bubble characteristics are therefore closely related to flotation performance, and both frother concentration (FC) and volumetric airflow rate (VA) can affect bubble generation, size, stability, and coalescence. See \citet{gonzalez2021two} for a more detailed explanation on bubbles formation.

High-resolution images (170 pixels/mm) were recorded with dimensions (our region of interest) $W = 29.0 mm \times 19.2 mm$. The volumetric airflow ($\VA$) rate rate (in L $\min^{-1}$) was measured at three levels, 5 L $\min^{-1}$, 8 L $\min^{-1}$ and 10 L $\min^{-1}$, while frother concentration ($\FC$) (in ppm) was analyzed at 5ppm, 10ppm and 15ppm. Six images were taken under the same  combination of factors levels (treatments). The complete dataset consists of 54 images organized by treatment factor combinations and replicates, and it is depicted in Figure \ref{fig_data} in Appendix~\ref{sec_appC}. Each image is represented as a marked spatial point pattern, with bubble centroids defining the point locations and bubble sizes the associated marks.

We first partition the observation window $W\subset {\rm I\!R}^2$ into a regular grid of cells $\{W_i\}_{i=1}^{s}$ with centers $\bm{x}_i\in{\rm I\!R}^2$, where $s$ denotes the number of grid cells. Let $y_{ij}^{cd}$ denote the number of bubbles in cell $W_i$ for replicate $j$ of the point pattern observed under factor levels $c\in \FC$ and $d\in \VA$. Thus,

$$ y_{ij}^{cd}=\#(Y_j^{cd}\cap W_i), $$

where $Y_j^{cd}$ denotes the observed point pattern for treatment combination $(c,d)$ and replicate $j$, with $i=1,\ldots,s$ and $j=1,\ldots,r$, where $r$ denotes the number of replicates (see Figure~\ref{fig_data2} in Appendix~\ref{sec_appW}). Additionally, for cells containing at least one bubble, $z_{ij}^{cd}\in{\rm I\!R}$ denotes the mean of the associated bubble-size marks within $W_i$. For empty cells, no bubble-size mark is available and $z_{ij}^{cd}$ is therefore undefined. Accordingly, the mark-related component $h$ introduced below 
is evaluated only for cells containing at least one observed bubble.

The stochastic model underlying the number of events $y^{cd}_{ij}$ is considered to follow a Poisson distribution, 
\begin{align}\label{eq_point_process}
y_{ij}^{cd} \mid f_{ij}^{cd}, \tau_j^{cd}
\sim
\textsf{Poisson}\left(
\textsf{exp}\big(f_{ij}^{cd}+\tau_j^{cd}\big)
\right).
\end{align}
The  parameter $\textsf{exp}\big(f_{ij}^{cd} + \tau^{cd}_j\big)$ represents the mean number of events in cell $W_i$, replicate $j$ and the treatment combination $(c,d)$. For an underlying point process, the expected count in a region is related to the integrated intensity over that region. Since all cells within a given grid configuration have equal area, spatial and treatment-related differences in expected cell counts can be interpreted proportionally in terms of differences in average intensity over the cells. Parameter $\tau_j^{cd}$ is a replicate-specific additive effect on the log expected-count scale.

The random effects $\{\tau^{cd}_{j}\}_{j=1}^{r}$ at the factor level combination $(c,d)$ model possible differences between the different point pattern realizations $(j=1,\dots,r)$ as offset effects from a multivariate normal,
$$
\{\tau^{cd}_{1},\ldots,\tau^{cd}_{r}\} \sim \mbox{Normal}(0, \Sigma^{cd}),
$$
where $\Sigma^{cd}$ is the variance-covariance matrix between replicate effects of the point pattern at levels $c$ and $d$. Using a multivariate normal for modeling replicate effects makes it possible to analyze relationships between replicates within a factor level combination, and thus further check for possible lack of complete randomness (i.e., i.i.d.) of such replicates.

Following the modeling framework described in Section~\ref{sec_anovagp} and Equation~\eqref{eq:401}, the underlying latent function $f_{ij}^{cd}$ is modeled as an AGP with a two-way ANOVA structure for the crossed factors $\VA$ and $\FC$. For cells in which bubble-size information is available, this general decomposition can be written as:
\begin{align}\label{eq_f_comp}
\begin{split}
    f(\bm{x}_i,z^{cd}_{ij},c,d) =&\, \mu(\bm{x}_i,z^{cd}_{ij}) + \alpha(\bm{x}_i,z^{cd}_{ij},c) + \beta(\bm{x}_i,z^{cd}_{ij},d) \\
    &+ (\alpha\beta)(\bm{x}_i,z^{cd}_{ij},c,d).
\end{split}
\end{align}

To distinguish the contributions of spatial location and bubble size to the modeled response, we further decompose the latent function additively into a spatial component $g$ and a mark-related component $h$. Since bubble size is observed only in cells containing at least one bubble, the latent predictor $f_{ij}^{cd}$ is defined as
\begin{equation}\label{eq_f}
f_{ij}^{cd} =
\begin{cases}
g(\bm{x}_i,c,d) + h(z_{ij}^{cd},c,d),
& \text{if } y_{ij}^{cd} > 0, \\[4pt]
g(\bm{x}_i,c,d),
& \text{if } y_{ij}^{cd} = 0.
\end{cases}
\end{equation}
Here, $g$ represents the spatial contribution to the log expected bubble count and is evaluated for all grid cells, whereas $h$ represents the contribution associated with mean bubble size and is evaluated only for cells containing at least one bubble. The spatial component $g$ is defined over the two-dimensional observation domain, whereas the mark component $h$ is defined over the positive domain of observed bubble sizes. Both components also depend on the categorical treatment factors FC and VA. 

The functions $g$ and $h$ are AGPs of $\bm{x}_i$ and $z^{cd}_{ij}$, respectively, with a two-way ANOVA structure of crossed factors $\VA$ and $\FC$, as follows:
\begin{align}
    g(\bm{x}_i,c,d) &= \mu^g(\bm{x}_i) + \alpha^g(\bm{x}_i,c) + \beta^g(\bm{x}_i,d) + (\alpha\beta)^g(\bm{x}_i,c,d), \label{eq_f_comp2_g} \\[-2mm]
    h(z^{cd}_{ij},c,d) &= \mu^h(z^{cd}_{ij}) + \alpha^h(z^{cd}_{ij},c) + \beta^h(z^{cd}_{ij},d) + (\alpha\beta)^h(z^{cd}_{ij},c,d), \label{eq_f_comp2_h}
\end{align}
The ANOVA decomposition of $g$ is therefore evaluated over the complete spatial grid, whereas the decomposition of $h$ is evaluated only over cells for which bubble-size information is available. 

For the present application, we use the categorical kernel specification with independent factor-level effects, i.e., correlations between distinct levels of each factor are set to zero. Level-specific constraints are imposed at the first level of each categorical variable, $c=5$ and $d=5$, which implies (as seen in Equation~\eqref{eq_level_constr}):
\begin{align}
\begin{split}
    &\alpha^g(\bm{x}_i,5) = 0, \; \beta^g(\bm{x}_i,5) = 0, \; (\alpha\beta)^g(\bm{x}_i,5,d) = 0,\\ \; &(\alpha\beta)^g(\bm{x}_i,c,5) = 0,
\end{split}\\[2mm]
\begin{split}
    &\alpha^h(z^{cd}_{ij},5) = 0, \; \beta^h(z^{cd}_{ij},5) = 0, \; (\alpha\beta)^h(z^{cd}_{ij},5,d) = 0,\\ \; &(\alpha\beta)^h(z^{cd}_{ij},c,5) = 0.
\end{split}
\end{align}
For cells containing at least one bubble, the ANOVA components of $f$ are correspondingly decomposed into additive spatial and mark-related contributions:
\begin{align}\label{eq_anova_comp}
\begin{split}
\mu(\bm{x}_i,z^{cd}_{ij})
    &= \mu^g(\bm{x}_i) + \mu^h(z^{cd}_{ij}), \\
\alpha(\bm{x}_i,z^{cd}_{ij},c)
    &= \alpha^g(\bm{x}_i,c) + \alpha^h(z^{cd}_{ij},c), \\
\beta(\bm{x}_i,z^{cd}_{ij},d)
    &= \beta^g(\bm{x}_i,d) + \beta^h(z^{cd}_{ij},d), \\
(\alpha\beta)(\bm{x}_i,z^{cd}_{ij},c,d)
    &= (\alpha\beta)^g(\bm{x}_i,c,d)
     + (\alpha\beta)^h(z^{cd}_{ij},c,d).
\end{split}
\end{align}
For empty cells, only the corresponding spatial components contribute to $f_{ij}^{cd}$, as specified in Equation~\eqref{eq_f}.

We evaluated the performance of the model across multiple regular grid configurations, with different numbers of equal-sized cells in each configuration, by comparing the log-likelihood for each configuration (see Figure~\ref{fig_elpd_time} in  Appendix~\ref{sec_appG}), and  selected a grid with 10 rows and 15 columns as the optimal configuration, in the sense that it achieves a balance between providing a detailed representation of the function and avoiding an excess of small cells, most of which would have zero counts. All subsequent results are presented at this resolution.
Bayesian inference on the joint probability distribution of parameters given the data was used as explained in Section~\ref{se_model_inference}, with the HMC sampling methodology implemented in the probabilistic programming software Stan~\citep{Stan} to infer the parameters.

\subsection{Function \texorpdfstring{$f$}{f}: Log of expected number of bubbles per grid cell}\label{sec_log_intensity}

The overall mean function $\mu(\bm{x}_i,z^{cd}_{ij})$ can be understood as the baseline and represents the mean of all other categories. The main effect function of factor $\VA$ is given by $\alpha(\bm{x}_i,z^{cd}_{ij},c)$ which represents the variation of $f$ as a function of $\VA$, given that it is null at $\VA=5 \; (c=5)$, independently of factor $\FC$ and relative to the overall mean function $\mu(\bm{x}_i,z^{cd}_{ij})$. Similarly, the main effect function of factor $\FC$ is given by $\beta(\bm{x}_i,z^{cd}_{ij},d)$ which represents the variation of $f$ as a function of $\FC$, given that it is null at $\FC=5 \; (d=5)$, independently of factor $\VA$ and relative to the overall mean function $\mu(\bm{x}_i,z^{cd}_{ij})$. The interaction effect function between factors $\VA$ and $\FC$ is given by $(\alpha\beta)(\bm{x}_i,z^{cd}_{ij},c,d)$ that represents relative effects, given that they are null in $c=5$ and $d=5$, to the main effect functions $\alpha(\bm{x}_i,z^{cd}_{ij},c)$ and $\beta(\bm{x}_i,z^{cd}_{ij},d)$ due to the fact that the two factors vary simultaneously from the reference cross-category.  

Function $f$ across the different factor level combinations can be expressed in terms of the factor components $\mu(\bm{x}_i,z^{cd}_{ij})$, $\alpha(\bm{x}_i,z^{cd}_{ij},c)$, $\beta(\bm{x}_i,z^{cd}_{ij},d)$, and $(\alpha\beta)(\bm{x}_i,z^{cd}_{ij},c,d)$ as follows:
\begin{align*}
\begin{cases}
      \mu (\bm{x}_i,z^{cd}_{ij})  &\text{for } c=5\, , \, d=5, \\
    \mu(\bm{x}_i,z^{cd}_{ij})+ 
    \alpha(\bm{x}_i,z^{cd}_{ij},c) &\text{for } c \in \{8,10\} \, , \, d=5,\\
    \mu(\bm{x}_i,z^{cd}_{ij})+ 
    \beta(\bm{x}_i,z^{cd}_{ij},d) &\text{for } c=5 \, , \, d \in \{10,15\},\\
    \mu(\bm{x}_i,z^{cd}_{ij})+ 
    \alpha(\bm{x}_i,z^{cd}_{ij},c)+ \\ \beta(\bm{x}_i,z^{cd}_{ij},d) 
    +(\alpha\beta)(\bm{x}_i,z^{cd}_{ij},c,d) &\text{for } c \in \{8,10\},  d \in \{10,15\},
    \end{cases}
\end{align*}
\noindent with $i=1,\dots,150$ representing the spatial grid cells and $j=1,\ldots,6$ representing the replicates. Function $f$ is a stochastic function and, using Bayesian inference, its posterior probability distribution can be estimated together with its components $\mu$, $\alpha$, $\beta$, $(\alpha\beta)$, similarly as seen in Section~\ref{se_model_inference}. Note that although the function $f$ is independent of the replicate-specific offset effects $\tau^{cd}_j$ (Equation~\eqref{eq_point_process}), it does depend on the marks $z^{cd}_{ij}$, which vary across replicates $j$. Therefore, $f$ and its factor components can be marginalized over replicates, yielding average functions across replicates.

\begin{figure}[!t]
    \centering
    \includegraphics[width = 0.45\textwidth]{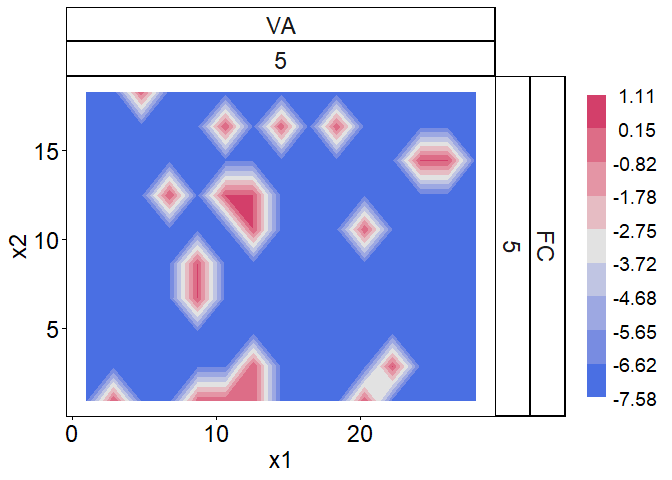}
    \includegraphics[width = 0.45\textwidth]{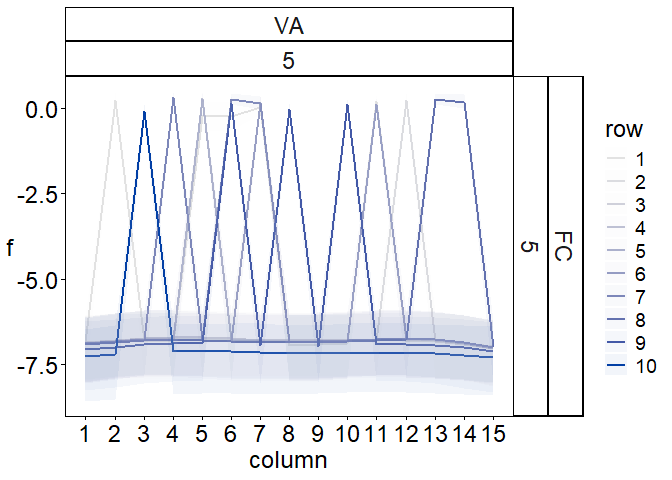}
    \caption{Mean of the posterior density of $\mu$ on the spatial grid region (left). Mean and $5th$ and $95th$ percentiles of slides drawn perpendicular to the posterior density of $\mu$ in the direction of the rows (row profiles) of the grid cells (right). The uncertainty is represented and the credibility of the function can be visually analyzed.}
    \label{Fig_mu}
\end{figure}

\begin{figure}[!t]
    \centering
    \includegraphics[width = 0.48\textwidth]{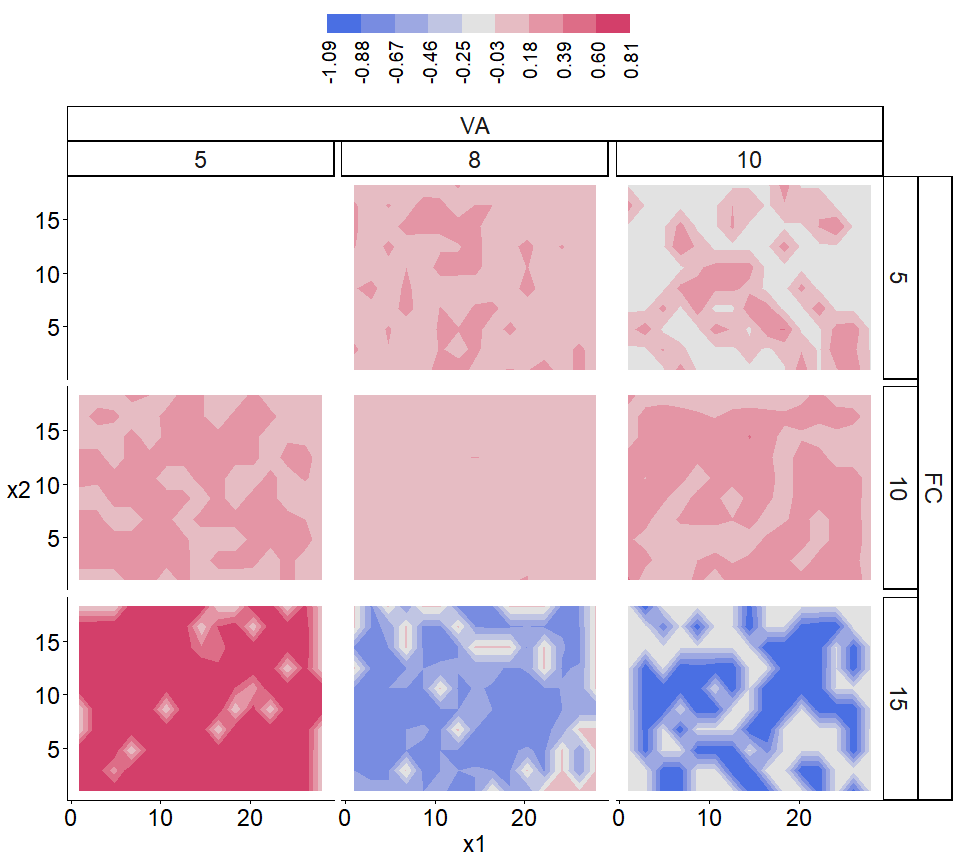}
    \includegraphics[width = 0.48\textwidth]{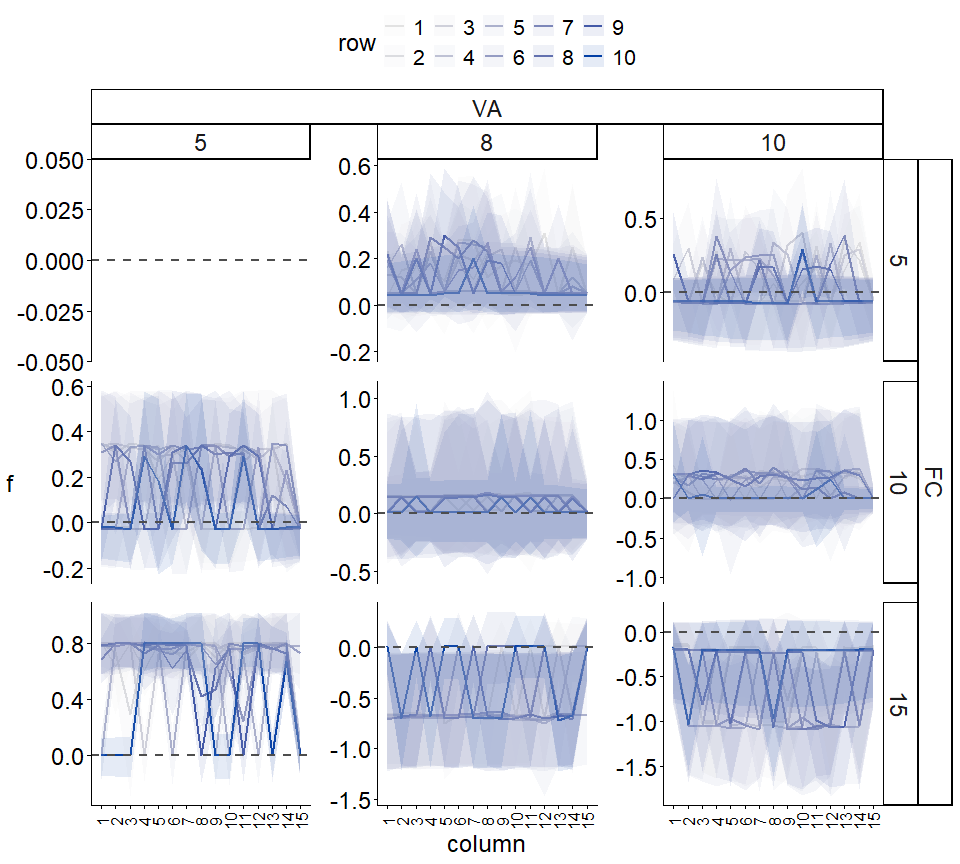}
    \caption{Mean of the posterior densities of the ANOVA components of function $f$ across the spatial grid region and per crossed categories of factors $\VA$ and $\FC$: the main effect function of factor $c \in \VA$, $\alpha(\bm{x}_i,z^{cd}_{ij},c)$, the main effect function of factor $d \in \FC$, $\beta(\bm{x}_i,z^{cd}_{ij},d)$, and the interaction effect function of the two factors, $(\alpha\beta)(\bm{x}_i,z^{cd}_{ij},c,d)$ (left). Posterior means and $5th$ and $95th$ percentiles of slides drawn perpendicular to their posterior densities in the direction of the rows (row profiles) of the grid cells (right). The uncertainty is represented and the credibility of each component of the function can be visually analyzed.}
    \label{fig_f}
\end{figure}

Figure~\ref{Fig_mu} shows the posterior density of $\mu$ across the grid cells of the spatial region. Figure ~\ref{Fig_mu} indicates that the density of the mean effect is spatially heterogeneous. Several regions display peaks of comparable magnitude, suggesting localized areas with relatively high contributions to the log expected bubble count. Figure~\ref{fig_f} shows the mean of the posterior densities of factor components, $\alpha$, $\beta$, and $(\alpha\beta)$ across the grid cells,
where the factor components are depicted and placed across the crossed categories as follows:
\begin{equation*}
    \begin{cases}
    \alpha(\bm{x}_i,z^{cd}_{ij},c) &\text{at } c \in \{8,10\} \, \& \, d=5, \\
    \beta(\bm{x}_i,z^{cd}_{ij},d) &\text{at } c=5 \, \& \, d \in \{10,15\},\\
    (\alpha\beta)(\bm{x}_i,z^{cd}_{ij},c,d) &\text{at } c \in \{8,10\} \, \& \, d \in \{10,15\},
    \end{cases}
\end{equation*}

\begin{figure}[!t]
    \centering 
    \includegraphics[width = 0.65\textwidth]{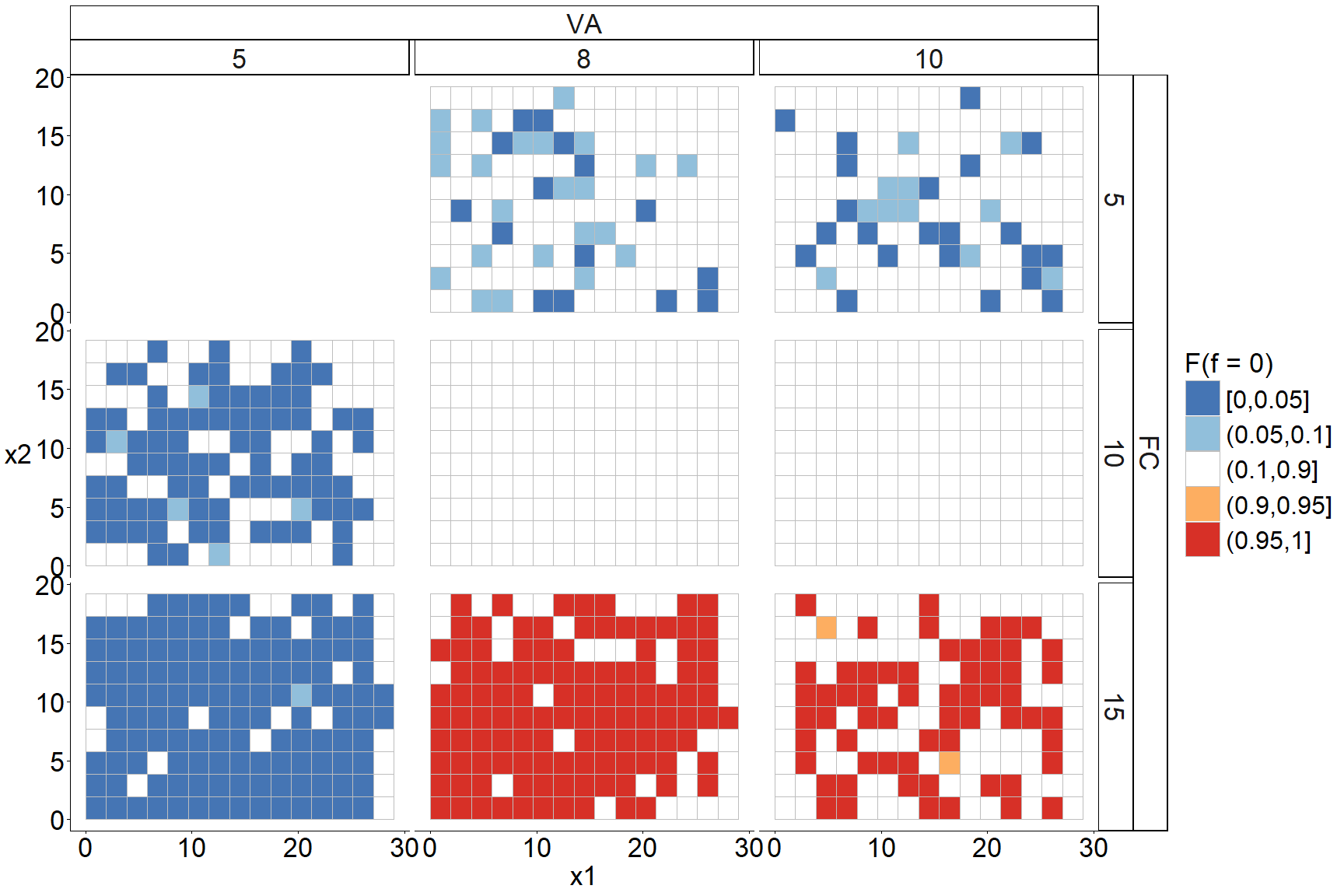}
    \caption{Probability that the ANOVA components $\alpha(\bm{x}_i, z^{cd}_{ij}, c)$, $\beta(\bm{x}_i, z^{cd}_{ij}, d)$, and $(\alpha\beta)(\bm{x}_i, z^{cd}_{ij}, c, d)$ are less than or equal to zero in each grid cell $W_i$, classified into five categories: (0–0.05) and (0.05–0.10), indicating effects credibly greater than zero; (0.10–0.90), indicating effects not credibly different from zero; and (0.90–0.95) and (0.95–1.00), indicating effects credibly less than zero.}
    \label{fig_f_credibility}
\end{figure}

The rigorous assessment of the differences in function $f$ between categories is given by the credibility of its factor components $\alpha$, $\beta$, and $(\alpha\beta)$. Their credibility can be determined through their posterior densities $p(\alpha)$, $p(\beta)$ and $p(\alpha\beta)$, evaluating their probabilities of being less than or greater than zero, as presented in equation~\eqref{eq_significance}. Figure~\ref{fig_f_credibility} shows the probabilities of $\alpha$, $\beta$ and $(\alpha\beta)$ of being less than zero (i.e. accumulated probabilities at the zero value of the parameter, for example, $F(\alpha = 0)$) in every grid cell $W_i$. Probabilities close to zero mean that most of the posterior probability mass of the parameter was placed above the zero value of the parameter, and probabilities close to one mean that most of the posterior probability mass of the parameter was placed below the zero value of the parameter. Commonly, probabilities less than the threshold $\eta=0.05$ or $\eta=0.10$ indicate that the parameter is credibly greater than zero, and probabilities greater than the threshold $1-\eta=0.95$ or $1-\eta=0.90$ indicate that the parameter is credibly less than zero. Otherwise, the parameter is said to be not credibly different from zero. 
The main effects $\beta(\bm{x}_i,z^{cd}_{ij},d)$, which represent the change in function $f$ as a function of factor $\FC$, independently of $\VA$ and relative to the overall mean effects $\mu(\bm{x}_i,z^{cd}_{ij})$, were credibly positive in the $55\%$ of the grid cells when $\FC=10$ and in $84\%$ of the grid cells when $\FC=15$, indicating a credible change occurred over a large portion of the observation region, especially when $\FC=15$. In the rest of the grid cells, the posterior of $\beta(\bm{x}_i,z^{cd}_{ij},d)$ was not credibly different from zero. On average in the region, the posterior means of $\beta(\bm{x}_i,z^{cd}_{ij},d)$ in $\FC=10$ were about $0.30$ with maximum errors around $0.25$, and in $\FC=15$ were about $0.80$ with maximum errors around $0.15$. These results support the conclusion that the log of the mean number of events of the point process (function $f$) increases significantly as factor $\FC$ increases, independently of factor VA, and that this increase occurred across a large portion of the study region, especially when factor $\FC$ reaches $15$.

On the other hand, the main effects $\alpha(\bm{x}_i,z^{cd}_{ij},c)$ were credibly different from zero only in $26\%$ and $23\%$ of the grid cells when $\VA=8$ and $\VA=10$, respectively. On average in the region, the posterior means of $\alpha(\bm{x}_i,z^{cd}_{ij},c)$ in $\VA=8$ were about $0.10$ with maximum errors around $0.25$, and in $\VA=10$ were about $-0.05$ with maximum errors around $0.25$. These results support the conclusion that function $f$ does not increase significantly as factor $\VA$ increases, independently of factor $\FC$, nor across a large portion of the study region. 

When the dependence between both factors was considered and they varied simultaneously, credible negative interaction effects appeared when factor $\FC$ changed from its reference level to level $15$, and factor $\VA$ changed from its reference level to levels $8$ and $10$ in $75\%$ and $42\%$ of the grid cells, respectively, indicating a credible change occurred over a large portion of the observation region, especially when $\VA=8$. Furthermore, for the latter the lowest probabilities of being lower than zero remain above $0.77$, as can be seen in Figure~\ref{fig_f_credibility}. On average across the region, the posterior means of these interaction effects were approximately $-0.40$ at $\VA=8$ and $-0.60$ at $\VA=10$, with maximum errors around $0.50$. These results support the conclusion that factors $\VA$ and $\FC$ interact when $\FC$ reaches its highest level of $15$, causing a credible decrease in function $f$, and that this decrease occurs in a large part of the study region.

These results indicate that increasing FC has a clear positive effect on the expected number of bubbles per grid cell, whereas the main effect of VA is substantially weaker. When FC reaches 15 ppm, however, its combination with VA levels of 8 or 10 L min$^{-1}$ produces negative interaction effects over a substantial part of the observation region.

\subsubsection{Spatial contribution \texorpdfstring{$g$}{g}}\label{sec_func_g}
\begin{figure}[!t]
    \centering
    \includegraphics[width = 0.45\textwidth]{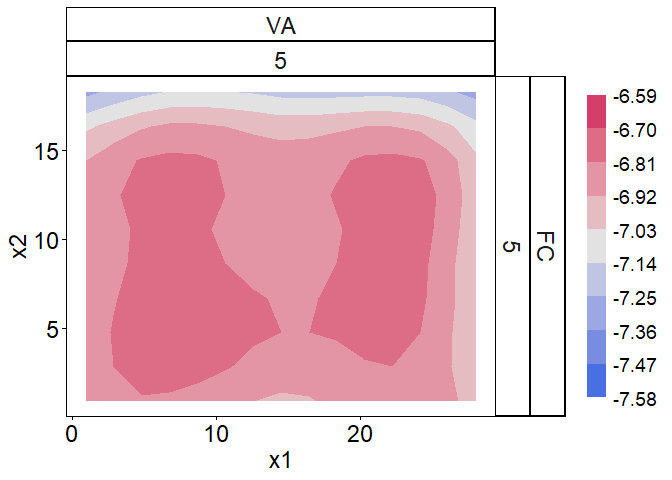}
    \includegraphics[width = 0.45\textwidth]{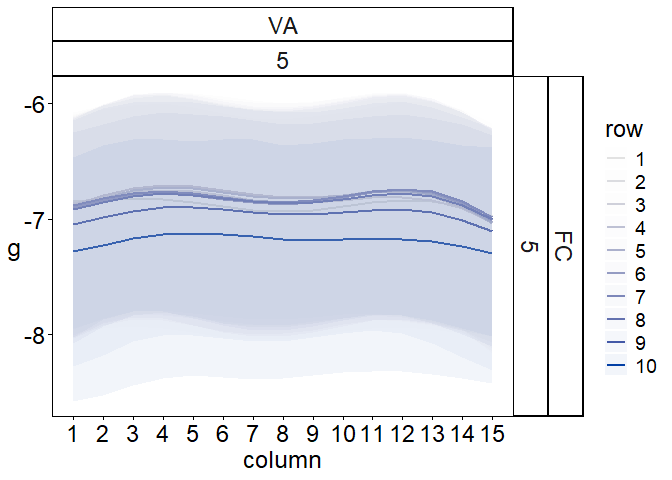}
    \caption{Mean of the posterior density of $\mu^g$ on the spatial grid region (left). Mean and $5th$ and $95th$ percentiles of slides drawn perpendicular to the posterior density of $\mu^g$ in the direction of the rows (row profiles) of the grid cells (right).}
    \label{Fig_mu_g}
\end{figure}

\begin{figure}[!t]
    \centering
    \includegraphics[width = 0.48\textwidth]{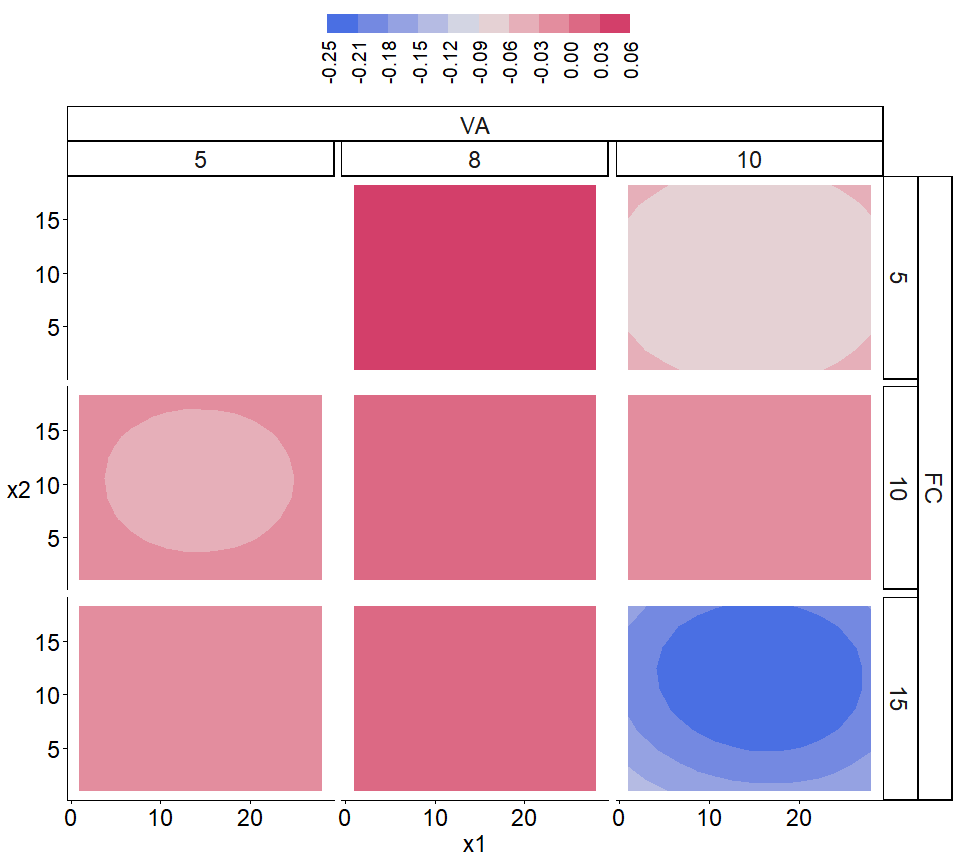}
    \includegraphics[width = 0.48\textwidth]{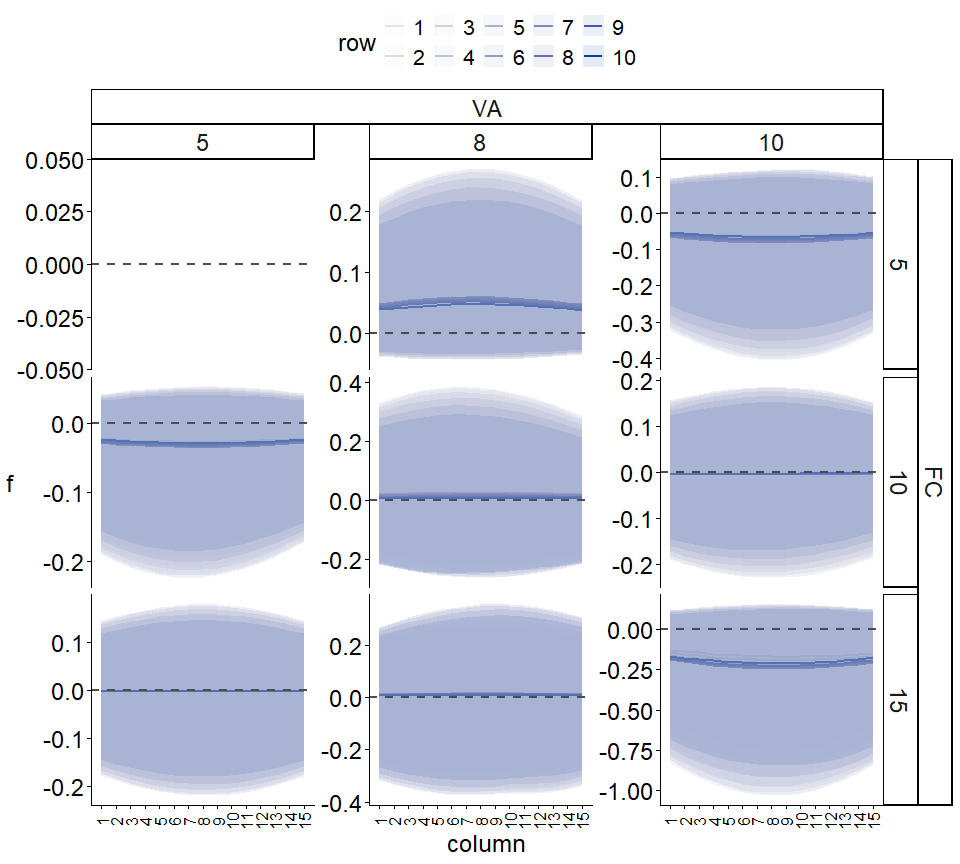}
    \caption{Mean of the posterior densities of factor components $\alpha^g(\bm{x}_i,z^{cd}_{ij},c)$, $\beta^g(\bm{x}_i,z^{cd}_{ij},d)$, and $(\alpha\beta)^g(\bm{x}_i,z^{cd}_{ij},c,d)$, over the whole spatial region and per crossed categories of factors $\VA$ and $\FC$ (left). Similarly, posterior means and 5th and 95th percentiles of row profiles (i.e., slides drawn perpendicular to the densities in the direction of the rows of the grid cells) from factor components (right).}
    \label{fig_g}
\end{figure}

In this section, the ANOVA factor decomposition of the spatial function $g$: $\mu^g(\bm{x}_i)$, $\alpha^g(\bm{x}_i,c)$, $\beta^g(\bm{x}_i,d)$, and $(\alpha\beta)^g(\bm{x}_i,c,d)$ in Equation~\eqref{eq_f_comp2_g} is evaluated. $\mu^g$ denotes the function $g$ in the reference crossed category $(c=5, d=5)$, and is formally interpreted as the baseline mean function of $g$, relative to which the main effects $\alpha^g$, $\beta^g$, and the interaction effects $(\alpha\beta)^g$ are defined as deviations. Figure~\ref{Fig_mu_g} shows the posterior density of $\mu^g$ across the grid cells. Figure~\ref{fig_g} depicts the main effects $\alpha^g$, $\beta^g$, and the interaction effects $(\alpha\beta)^g$ placed in crossed categories as follows:
\begin{equation}
    \begin{cases}
    \alpha^g(\bm{x}_i,c) &\text{at } c \in \{8,10\} \; \& \; d=5, \\
    \beta^g(\bm{x}_i,d) &\text{at } c=5 \; \& \; d \in \{10,15\},\\
    (\alpha\beta)^g(\bm{x}_i,c,d) &\text{at } c \in \{8,10\} \; \& \; d \in \{10,15\},
    \end{cases}
\end{equation}

The main effects $\alpha^g(\bm{x}_i,c)$ and $\beta^g(\bm{x}_i,d)$ and the interaction effects $(\alpha\beta)^g(\bm{x}_i,c,d)$ resulted in very soft effects and also were not credibly different from zero in all cross-categories of factors as the $95\%$ credible intervals contain the zero value (Figure~\ref{fig_g}-right), leading to the conclusion that varying the factors $\VA$ and $\FC$, either independently or simultaneously, do not affect significantly the spatial function component $g$. 

The spatial component $g$ captures variation in the log expected bubble counts associated with spatial location after accounting for the contribution of bubble size. The posterior mean of $\mu^g$ is estimated to lie within the interval $[-7.58, -6.59]$, corresponding to the lowest values of $f$ in Figure~\ref{Fig_mu}. 
The estimated main and interaction effects of FC and VA on $g$ are small, and their credible intervals include zero across the treatment combinations considered. This indicates that relatively little of the treatment-related variation in the modeled response is associated with the spatial component.

\subsubsection{Bubble size (mark) contribution \texorpdfstring{$h$}{h}}\label{sec_mark_component}
Now the ANOVA factor components of the mark function $h$, $\mu^h(z^{cd}_{ij})$, $\alpha^h(z^{cd}_{ij},c)$, $\beta^h(z^{cd}_{ij},d)$, and $(\alpha\beta)^h(z^{cd}_{ij},c,d)$ in Equation~\eqref{eq_f_comp2_h} are evaluated. 
In contrast to the presentation of results for function $f$, function $h$ was not averaged over replicates; instead, it is plotted for each replicate, revealing a clear mixing of effects across replicates. 

\begin{figure}[!t]
    \centering
    \includegraphics[width = 0.39\textwidth, trim=0 0 3cm 0, clip]{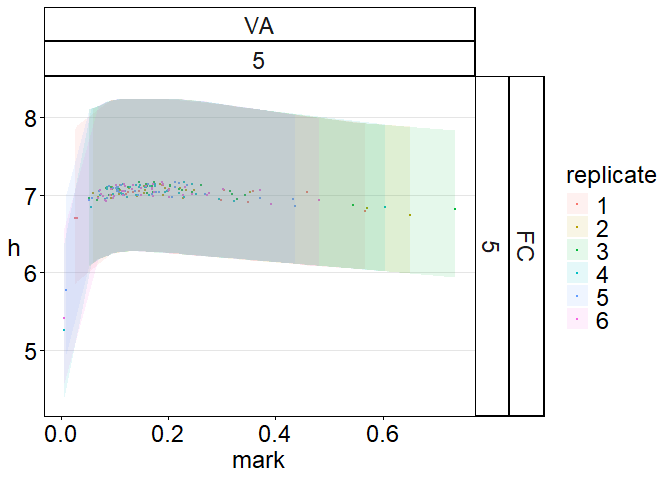}
    \includegraphics[width = 0.59\textwidth]{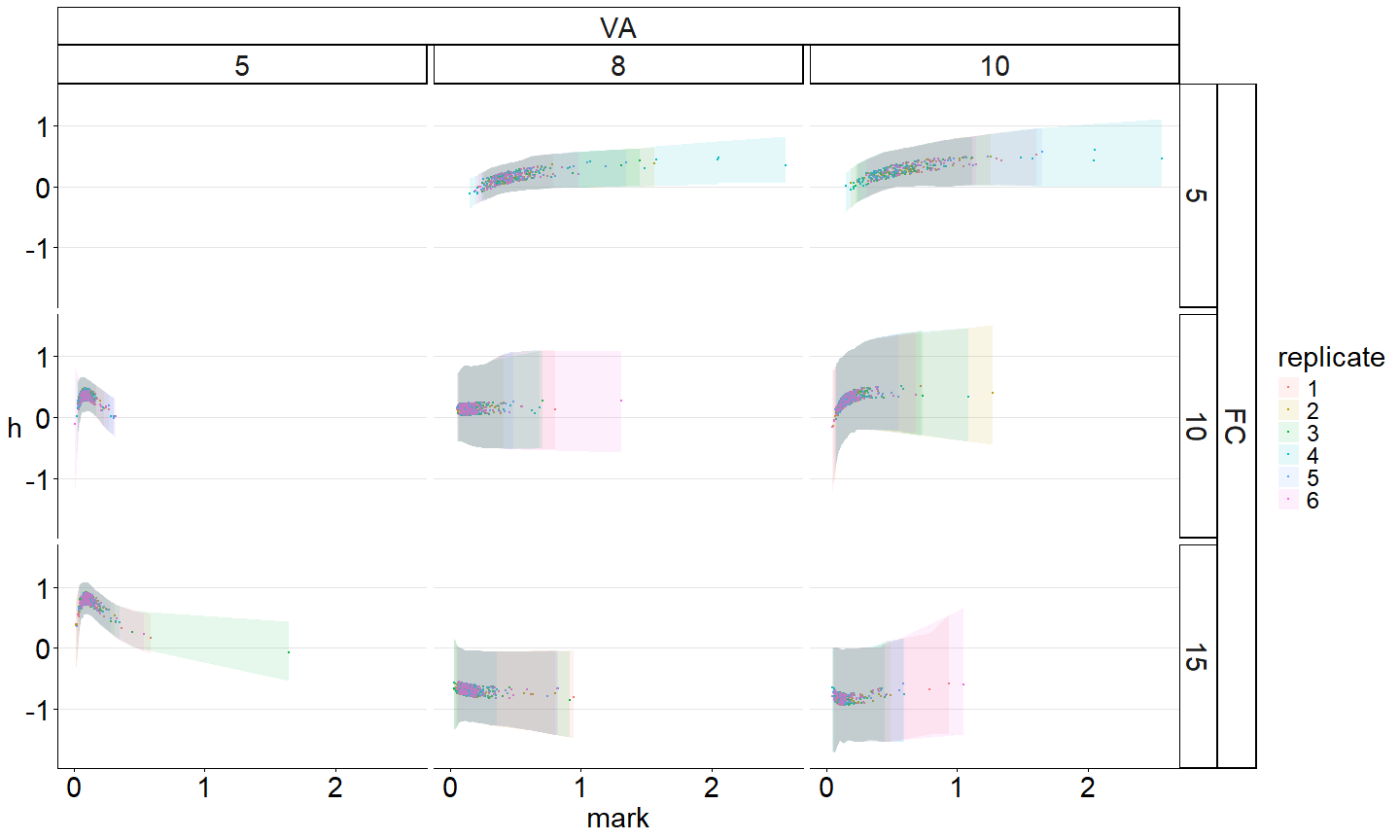}    
    \caption{
    Mean and $5th$ and $95th$ percentiles of the posterior densitiy of $\mu^h(\bm{z}_{ij})$ (left). Mean and $5th$ and $95th$ percentiles of the posterior probability distribution of the mark function component $h$ as a function of bubble marks at replicate $j=1$ and per crossed categories of factors $\VA$ and $\FC$ (right).}
    \label{fig_h}
\end{figure}

The function $h$ concentrates the highest values of $f$ because, in addition to modeling how $f$ varies with the size of the bubbles, it serves as an indicator of the presence of the bubble. For this reason, it is reasonable that the variation in $f$ associated with the treatment factors $\VA$ and $\FC$ is primarily captured by component $h$, rather than by component $g$. Thus, the main effects $\beta^h(z^{cd}_{ij},d)$ increase with higher levels of $\FC$, independently of $\VA$ (Figure~\ref{fig_h}). On average, these effects were approximately $0.4$ at $\FC=10$ and $0.8$ at $\FC=15$, with maximum errors around $0.2$, consistent with the patterns observed in Figure~\ref{fig_f}.
Moreover, the interaction component $(\alpha\beta)^h(z^{cd}_{ij},c,d)$ exhibits a decrease when both factors vary simultaneously, particularly when $\FC$ reaches its highest level ($\FC=15$) and $\VA$ is set to either $8$ or $10$. On average these effects were about $-0.6$ (with maximum errors of approximately $0.8$) for $\VA=8$, and about $-0.7$ (with maximum errors of approximately $1.0$) for $\VA=10$, again reflecting the behavior observed in Figure~\ref{fig_f}. 

The estimated mark contribution decreases as mean bubble size increases, consistent with fewer bubbles being observed in cells containing larger bubbles. An increase in the log expected counts is observed only with very small bubble sizes. The strongest treatment-related changes in $f$ are captured by the mark component, particularly through the main effects of FC and the negative $\FC-\VA$ interaction at the highest FC level. In contrast, the corresponding treatment effects in the spatial component $g$ are comparatively small. These results suggest that the variation in the log expected bubble counts is primarily associated with the bubble-size component rather than the spatial component. This observation is consistent with the fact that the size of a bubble directly influences the number and spatial distribution of the bubbles.

Decomposing function $f$, together with its ANOVA factor components, into spatial and mark contributions has enabled us to identify an increasing effect of factor $\FC$, as well as a decreasing effect when both factors vary simultaneously, on the expected bubble counts, by looking at the mark-related component (function $h$) after the contribution of the space (function $g$) was isolated. 

\subsection{Effects related to the replicates}
Replicate-specific effects were included as additive multivariate normal random effects on the log expected bubble count (function $f$). Using covariances between random effects in a multivariate normal allows for certain non-random structure between replicate effects. Figure~\ref{fig_rnef} in Appendix~\ref{sec_appD} shows  posterior distribution of the replicates random effects $\tau^{cd}_{j}$ and their variances from the multivariate normal, per replicates $j=1,\ldots 6$ and per cross-categories of factors $c \in \VA$ and $d \in \FC$.  Figure~\ref{fig_rnef3} in Appendix~\ref{sec_appD} shows  the posterior correlations between replicates random effects per cross-categories of factors $c \in \VA$ and $d \in \FC$. The random effects are similar across categories, indicating that they are not influenced by the category to which they belong. They exhibit comparable variances, and their covariances are close to zero, suggesting that the replicated effects behave as independent and identically distributed (i.i.d.) random variables.

\subsection{Discussion on the results of the mineral flotation process}

The experimental design evaluates the interaction between  $\FC$ and $\VA$. $\FC$ primarily controls bubble size and stability; while higher concentrations enhance fine-particle attachment, excessive levels risk over-stabilizing the froth and inducing gangue entrainment. Conversely, $\VA$ dictates gas holdup and turbulence. Although higher air rates increase collision frequency, excessive flow can trigger aggregate detachment and bubble coalescence. Accordingly, flotation performance depends on the joint optimization of these parameters to balance recovery against selectivity.

Based on the Gaussian process modeling combined with an ANOVA decomposition of effects, the experimental results revealed several key findings. When $\VA$ was held constant in its minimum level, an increase in $\FC$ systematically led to an increase in the number of bubbles, consistent with the known stabilizing role of frother on bubble formation and preventing coalescence. However, a notable interaction effect was identified: when combining higher airflow rates ($\VA = 8$~L/min and $10$~L/min) with the highest frother concentration ($\FC = 15$~ppm), the number of bubbles decreased. This behavior suggests a complex interaction between turbulence intensity and frother saturation effects, where high turbulence at elevated $\VA$ may dominate frother stabilization, leading to bubble coalescence despite high $\FC$. 

Flotation recovery depends on the collision, attachment, and stability of mineral particles. Bubble size is the critical variable in this process; since bubble volume $V$ scales with the cube of the radius ($V \propto r^3$) while surface area $A$ scales with the square ($A \propto r^2$), reducing the bubble diameter significantly increases the total surface area available for a fixed volume of air. By generating a higher concentration of small bubbles, the process maximizes the cumulative attachment interface, leading to more frequent particle-bubble collisions and higher recovery rates.

The decomposition of the modeled response further indicates that the treatment-related effects are primarily associated with bubble size. The spatial component shows comparatively small variation across treatment conditions, whereas the mark component captures most of the estimated FC effects and $\FC-\VA$ interactions. Smaller mean bubble sizes are associated with larger expected bubble counts within occupied cells, consistent with the geometric relationship between bubble size and the number of bubbles that can occupy a given region.

These results suggest that operating conditions combining VA levels of $8$--$10$~L/min with $\FC = 15$ ppm may favor lower bubble counts, whereas increasing FC without a concurrent increase in VA tends to produce more numerous bubbles. 
Such information can contribute to the selection of operating conditions aimed at controlling bubble population characteristics, which are relevant to flotation performance.

Optimizing $\VA$ and $\FC$ enables precise control over bubble population dynamics, which is fundamental to enhancing flotation circuit performance. Specifically, regulating bubble size and density stabilizes the froth phase and minimizes gangue entrainment, simultaneously improving concentrate grade and recovery efficiency. Furthermore, quantifying the interactions between these parameters enhances process robustness and reduces operational variability across fluctuating feed conditions. Consequently, this study provides a systematic framework for parameter tuning, demonstrating that data-driven optimization of bubble generation is essential for maximizing metallurgical outcomes.

\section{Conclusions}\label{conclusion}

Motivated by the analysis of bubble populations in a mineral flotation experiment, we formulated the replicated marked spatial point-pattern response within a Bayesian functional ANOVA framework based on additive Gaussian processes, using mixed-domain covariance functions that combine continuous kernels over the functional input domain with categorical kernels representing the levels of the experimental factors. This structure allows the overall functional variation to be decomposed into main effects associated with the levels of each factor and interaction effects associated with combinations of factor levels, subject to appropriate identifiability constraints. This formulation allows the effects of frother concentration and volumetric airflow rate, and their interaction, to be evaluated as functions over the observation domain while separating spatial and bubble-size contributions to the modeled response. As a methodological extension of the GP-based functional ANOVA framework, we also generalized standard categorical covariance functions to allow dependence between factor levels to be modeled when appropriate, an aspect that has received limited attention in the existing literature. This modeling strategy provides a flexible and fully probabilistic alternative to classical spatial summary statistics while remaining interpretable within an ANOVA context.

We have constructed credible intervals using a pointwise methodology, which provides an intuitive and localized measure of uncertainty for each spatial location. This approach allows for a clear interpretation of the uncertainty in the expected bubble counts across the spatial grid. However, an alternative and potentially more comprehensive approach is to consider jointly credible spatial regions, which account for the spatial dependence structure and provide a global assessment of uncertainty across the entire domain. While such jointly credible intervals are beyond the scope of this work, they represent an important direction for future research. Readers interested in methodologies for constructing jointly credible spatial regions may refer to \citet{flury2022pipeline} and \citet{flury2021identification}, where these concepts are explored in greater depth.

In addition, in our analysis we selected some particular forms of the involved kernels. We leave open the possible use of other forms, perhaps more suitable to the problem at hand. We have also restricted to regular cells when calculating the number of points per cells. Additional grid structures, such as Voronoi cells, could be implemented.

We provide a complete analysis of a two-way ANOVA experiment for the bubbles data highlighting which factors are credible as being informative on the changes in the expected bubble counts and their spatial variation across treatment conditions, and if there is an inherent interaction between such factors. The incorporation of the bubble diameters as marks in the model proved to be valuable, as it directly impacted on the spatial point pattern. Specifically, larger bubbles led to a decrease in the overall number of bubbles, thereby amplifying the effect of the marks relative to the spatial locations. 

Our findings are consistent with those of \citet{gonzalez2021two}, who analyzed the same data set using statistical tests for two-way factorial experiments of spatial point patterns based on second-order summary functions. 
Although the two approaches address different characteristics of the point patterns, both provide evidence that the experimental conditions influence the observed bubble population. The present analysis additionally characterizes how these effects vary over the observation domain and indicates that treatment-related variation is primarily associated with bubble size rather than spatial location.

 \subsection{Disclaimers}

\textbf{Software}
Stan was used for the practical computation of the modeling framework due to its flexibility and transparency. 
All results in this study were obtained without reliance on a server.

\textbf{Data availability}
The data that support the findings of this study are openly available in figshare at under item number 29124344. 

\textbf{Generative AI Disclosure Statement}
ChatGPT (OpenAI, version GPT-5.2) was used exclusively for language editing and stylistic refinement. No scientific content, data, or analyses were generated by the tool.

\paragraph{Funding.} Gabriel Riutort-Mayol  was supported by the Grant CD21/00186—Sara Borrell (from Instituto de Salud Carlos III, Spain), and PID2023-148081NB-I00 and PID2022-141555OB-I00 (from Ministry of Science, Spain). Yandira Cuvero was  supported by Proyect PIS-23-18 (Escuela Politécnica Nacional del Ecuador). Jorge Mateu was supported by 
research project PID2022-141555OB-I00 from Ministry of Science, Spain.

\paragraph{Acknowledgments.} To Harri L\"ahdesm\"aki and Nikolas Siccha from the Department of Computer Science, Aalto University for their thoughtful comments and discussion on Gaussian processes with categorical effects.

\bibliographystyle{plainnat}
\bibliography{references}

\appendix

\section{Sum-to-zero categorical kernels}\label{sec_A1}

To facilitate interpretation by separating the effect of categorical variables from the overall mean, the 
zero-sum of the effects of different categories of a variable can be implemented in a sum-to-zero categorical kernel
\begin{equation}\label{eq_kzs}
    k_{cat}(c,\,c') = \left\{\begin{aligned}
        1,&\ \ \text{if } c = c', \\
        \frac{1}{1-M},&\ \ \text{if } c \neq c'.
    \end{aligned}\right.
\end{equation}
A sum-to-zero kernel that models the interaction between two categorical variables by encoding the effects of combined categories in the co-interaction variables can be specified as follows
\begin{equation}\label{eq_kzs_int}
    k_{cat}((c,d),(c',d')) = \left\{\begin{aligned}
        1,&\ \ \text{if } c = c' \; \& \; d = d', \\
        \frac{1}{1-M_{\mathcal{C}}M_{\mathcal{D}}},&\ \ \text{if } c \neq c' \; \text{or} \; d \neq d'.
    \end{aligned}\right.
\end{equation}
Alternative sum-to-zero categorical kernel constructions can be found in \citet{kaufman2010bayesian}.

\section{Sum-to-zero categorical kernels with correlated group effects}\label{sec_A2}

Those categorical kernels that take into account correlations between categories, as introduced in Equation~\eqref{eq_kcat_corr}, can also be defined to fulfill the zero-sum of the effects of different categories of a variable or of the co-interaction of two variables by imposing the following constraints
\begin{equation}\label{eq_kcat_corr_const}
1 + \sum_{c' \neq c}^{M_{\mathcal{C}}} \rho(c,c') = 0, \hspace{5mm} \forall c \in \mathcal{C}
\end{equation}
and
\begin{equation}\label{eq_kcat_int_corr_const}
1 + \sum_{(c',d') \neq (c,d)}^{M_{\mathcal{C}} \cdot M_{\mathcal{D}}} \rho((c,d),(c',d')) = 0, \hspace{5mm} \forall (c,d) \in \mathcal{C} \times \mathcal{D},
\end{equation}

to the categorical kernels in \eqref{eq_kcat_corr} and \eqref{eq_kcat_int_corr}, respectively.

\section{Mineral flotation dataset}\label{sec_appC}

\begin{figure}[!t]
    \centering
    \includegraphics[width = 0.75 \textwidth]{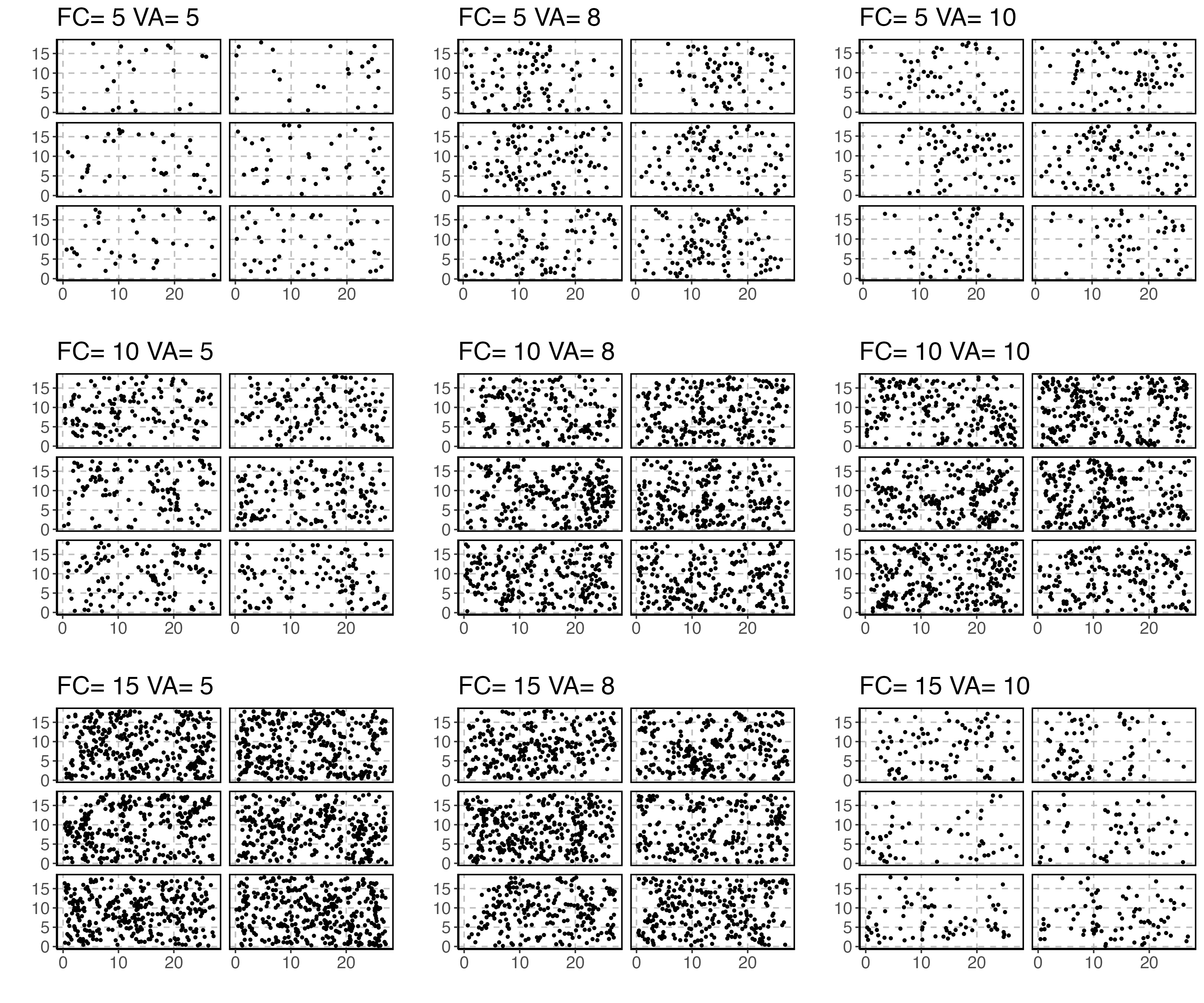}
    \caption{Spatial point patterns of floating bubbles corresponding to each factorial combination of frother concentration ($\FC$) and volumetric airflow ($\VA$). For every treatment combination, six independent realizations of the spatial point pattern are provided.}
    \label{fig_data}
\end{figure}

Figure~\ref{fig_data} depicts the complete dataset of the observed spatial point patterns organized by treatment factor combinations and replicates.
\section{Discretizing the observation window}\label{sec_appW}

\begin{figure}[!t]
    \centering
    \includegraphics[width =  0.45\textwidth]{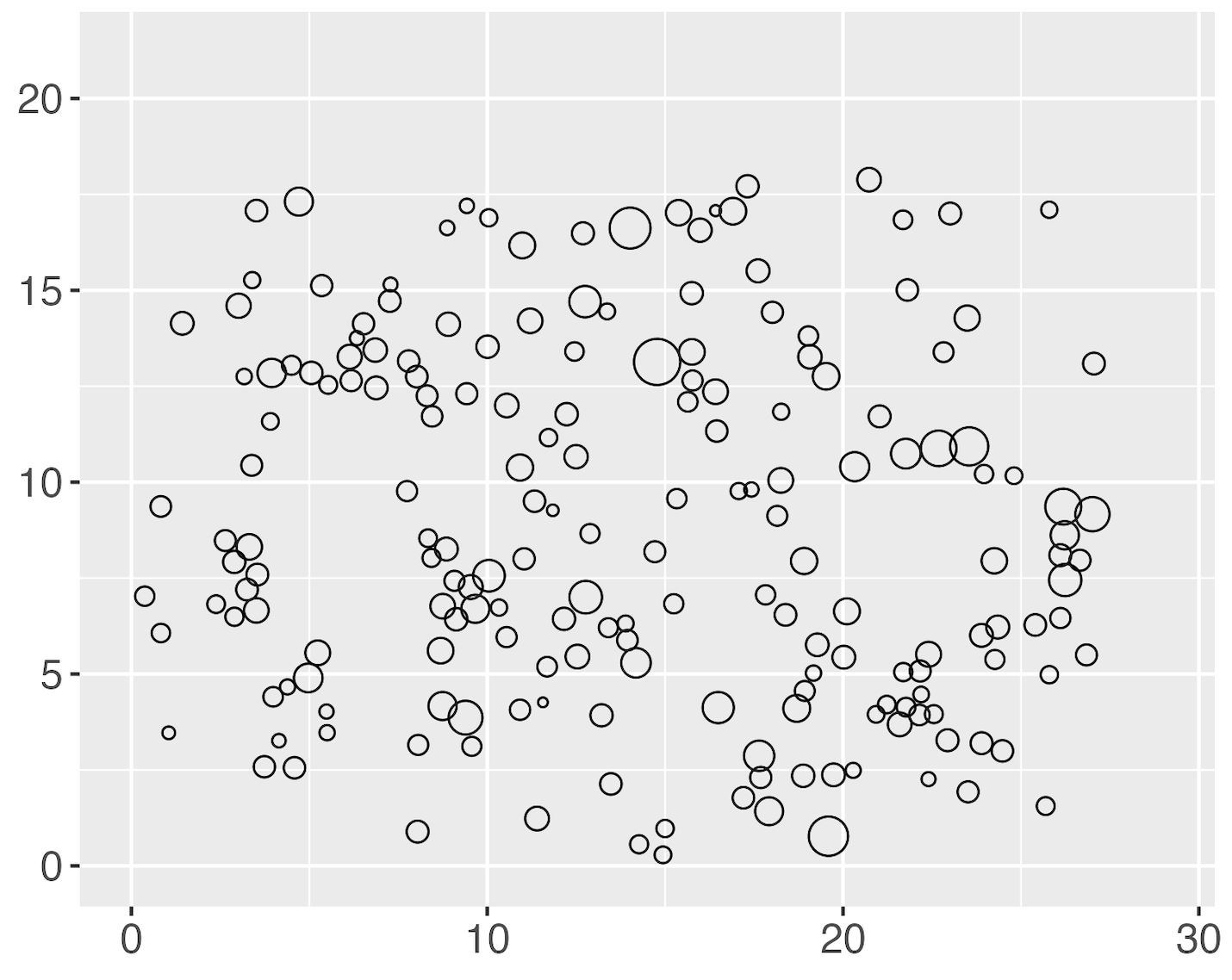}
    \includegraphics[width =  0.45\textwidth]{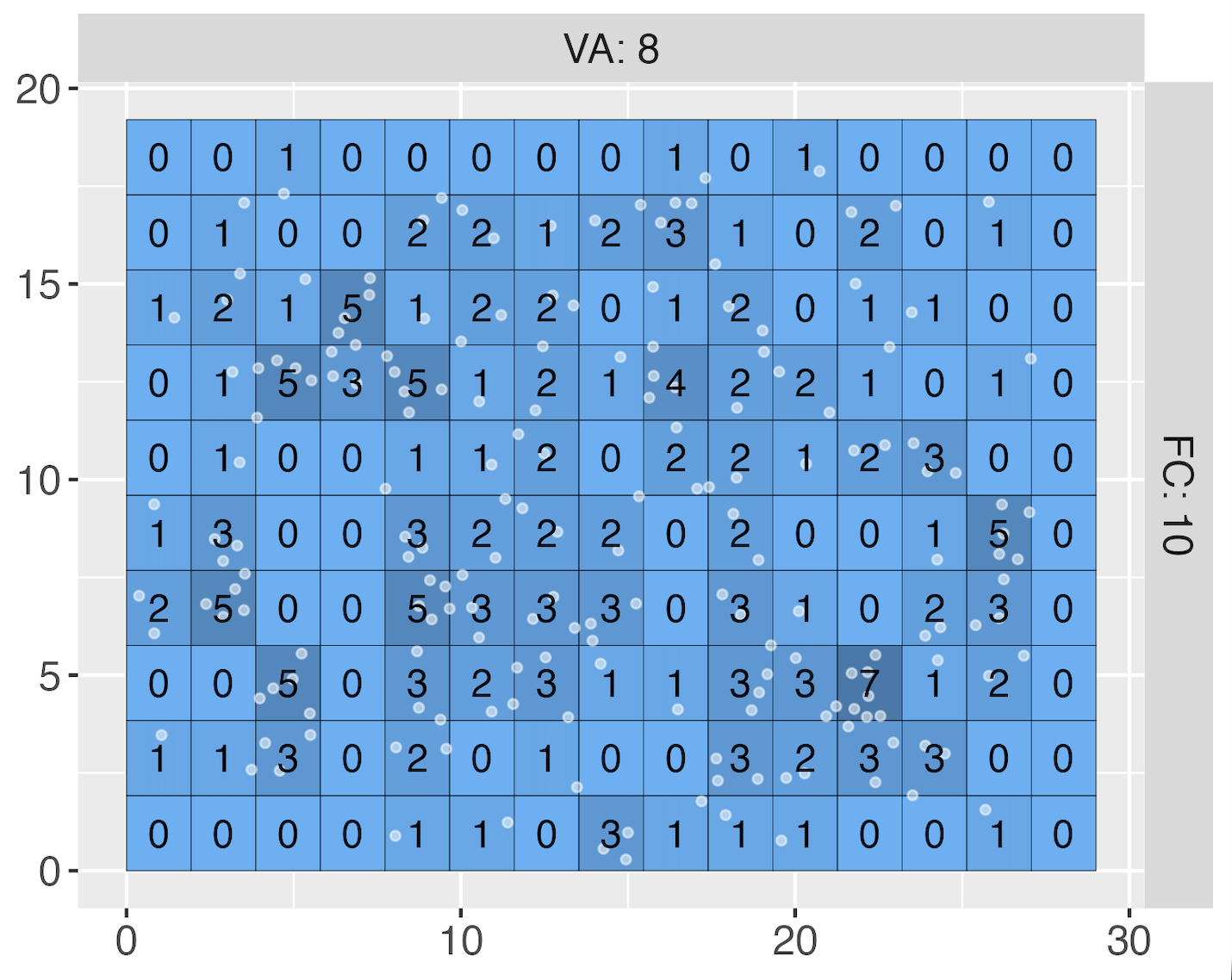}
    \caption{Observed marked point pattern at the crossed categories $\VA=8$ and $\FC=10$, and replicate $j=1$. Each point represents the location of the bubble, and the associated mark is depicted by the size of the circle centered at that location (left). Discretization of the point pattern (represented in white dots) by a $10\, \text{(rows)} \times 15\, \text{(columns)}$ ($s=150$) regular grid, with the counts $y^{cd}_{ij}$ of events (bubbles) in every grid cell $W_i$ (right).}
    \label{fig_data2}
\end{figure}

The observation window $W \subset {\rm I\!R}^2$ was discretized into a regular set of cells $\{W_i\}_{i=1}^{s}$ of center $\bm{x}_i \in {\rm I\!R}^2$, where $s$ denotes the number of grid cells. In this context, the original spatial point patterns transform into a vector of observations corresponding to the counts in every grid cell $y^{cd}_{ij}$, with $y^{cd}_{ij} = \# (Y^{cd}_{j} \cap W_i)$ (see Figure \ref{fig_data2}), where $Y^{cd}_{j}$ is the point pattern at cross-category $(c,d)$ and replicate $j$, with $i=1, \ldots, s$ and $j=1, \ldots, r$, where $r$ denotes the number of replicates.

\section{Impact of Grid Configuration on Model Performance}\label{sec_appG}

\begin{figure}[!t]
    \centering
    \includegraphics[width = 0.45 \textwidth]{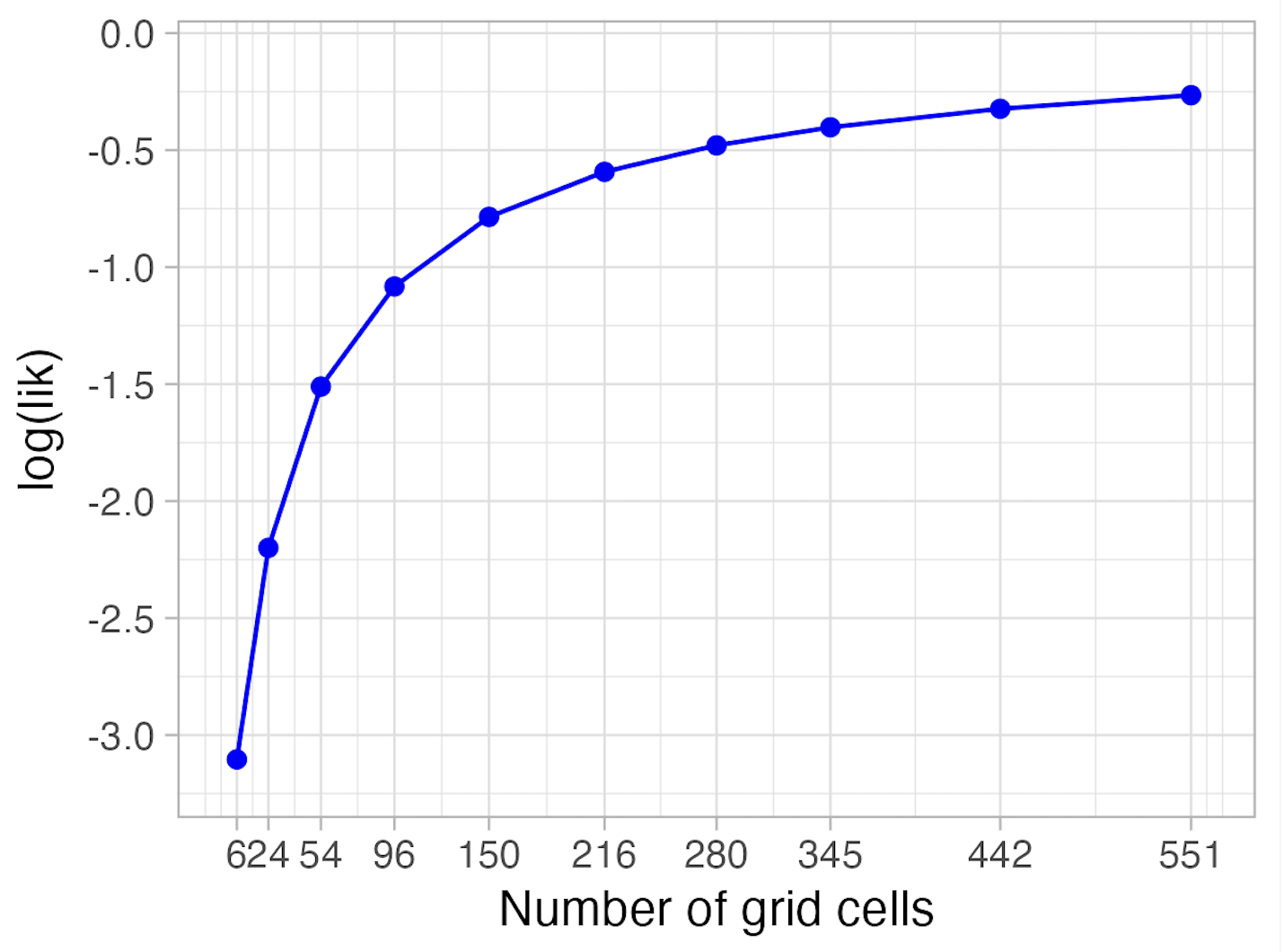}
    \includegraphics[width = 0.45 \textwidth]{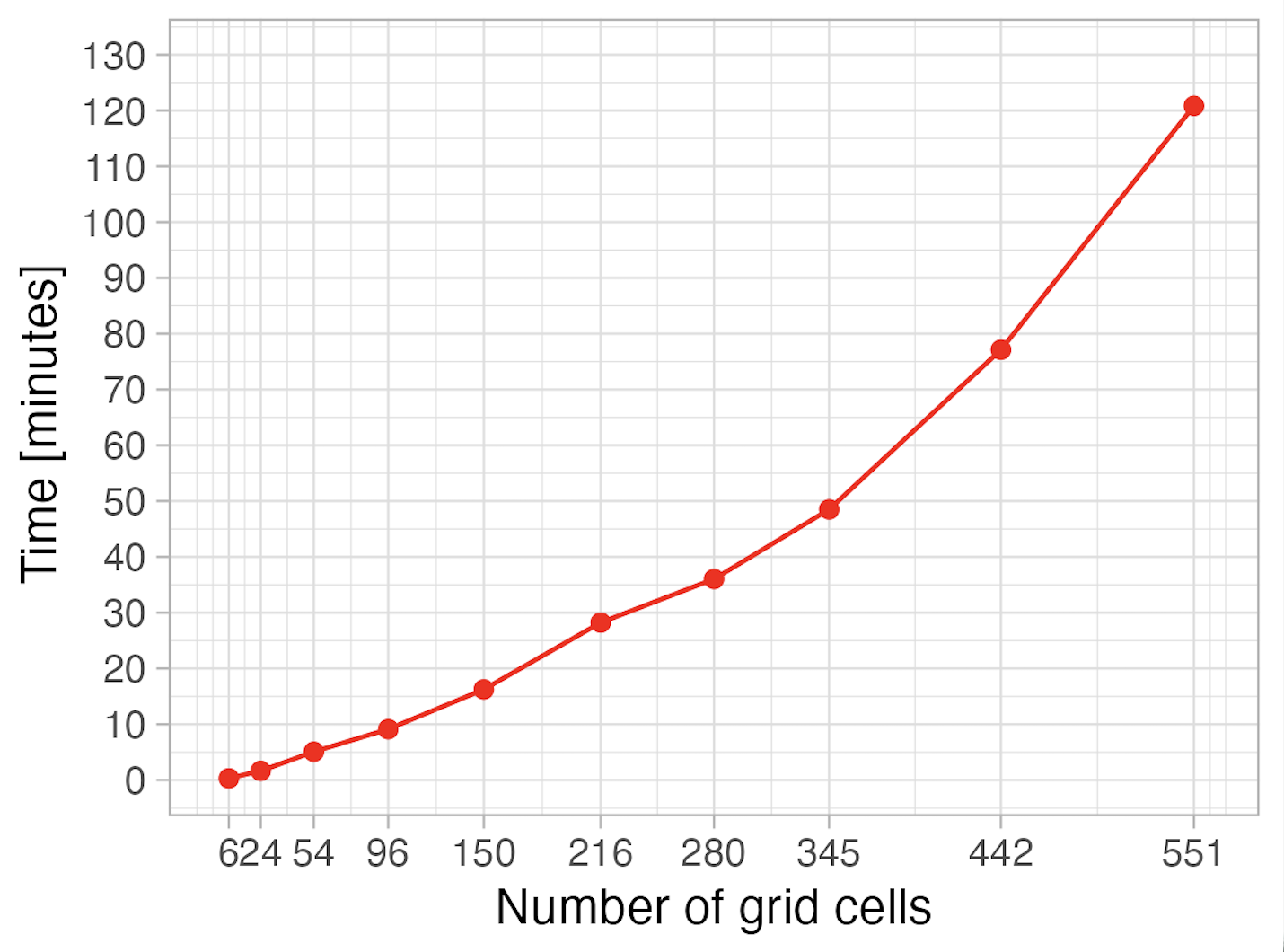}
    \caption{Log-likelihood and convergence time of the model with different grid configurations (i.e., grids with varying numbers of cells).}
    \label{fig_elpd_time}
\end{figure}

Figure~\ref{fig_elpd_time} shows the model’s performance across different grid configurations, each varying in the number of cells. The comparison is based on the log-likelihood values and the convergence time of the model for each setup.

\section{Effects related to the replicates}\label{sec_appD}

\begin{figure}[!t]
    \centering
    \includegraphics[width = 0.49\textwidth]{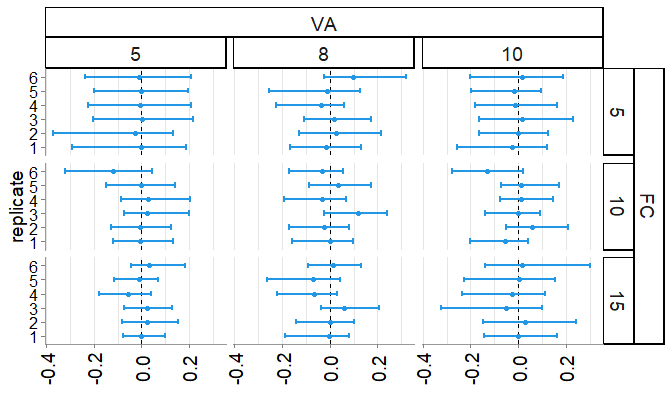}
    \includegraphics[width = 0.49\textwidth]{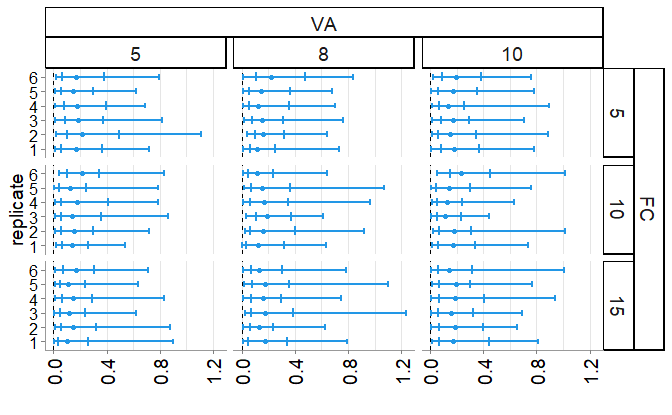}
    \caption{Mean and $5th$ and $95th$ percentiles of the posterior probability distribution of the random effects $\tau^{cd}_{j}$ (left) and their variances (right) due to replicates $j=1,\ldots 6$ per crossed categories of factors $c\in \VA$ and $d\in \FC$. }
    \label{fig_rnef}
\end{figure}

\begin{figure}[!t]
    \centering
    \includegraphics[width =  \textwidth]{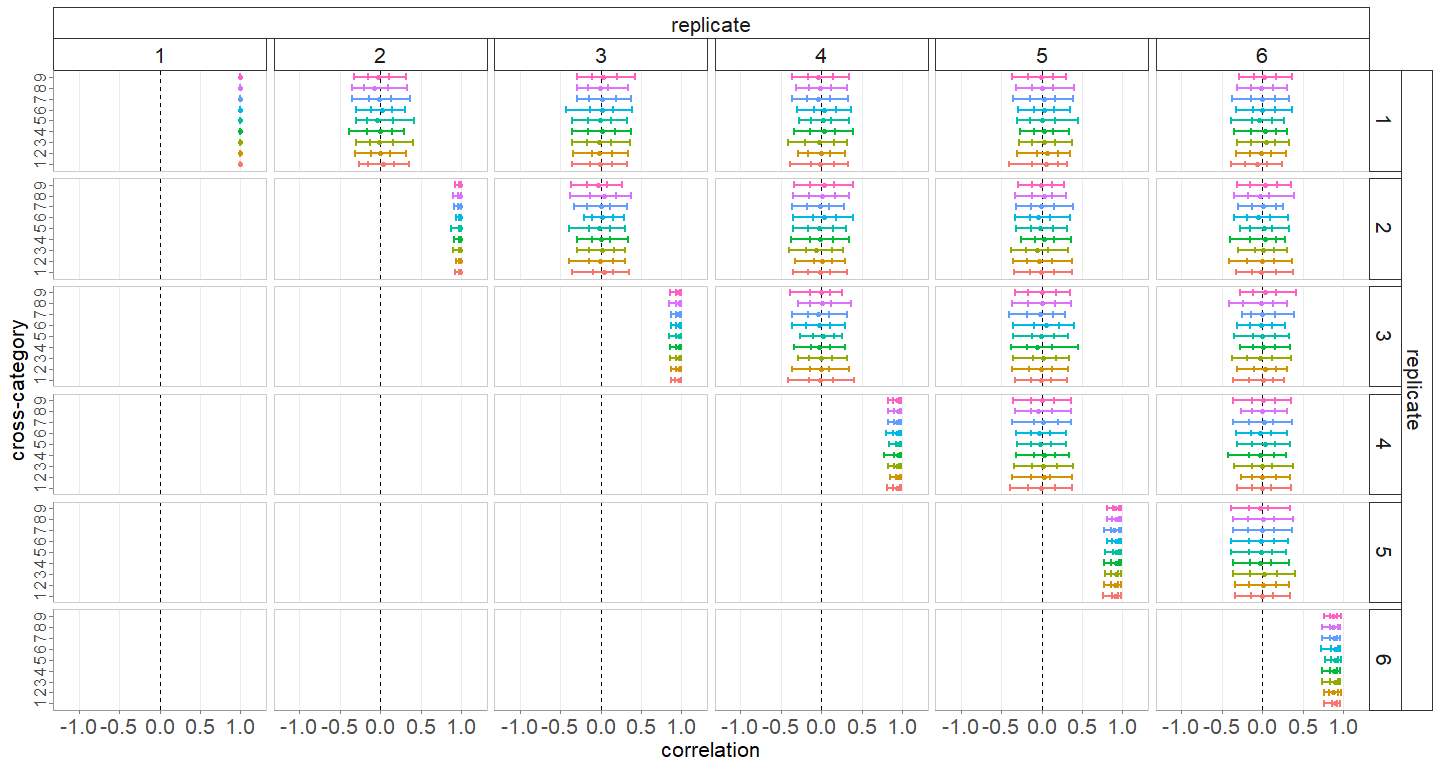}
    \caption{Mean and $5th$, $25th$, $75th$, and $95th$ percentiles of the posterior distribution of the correlations between replicates random effects per cross-categories of factors $c \in \VA$ and $d \in \FC$.}
    \label{fig_rnef3}
\end{figure}

Figure~\ref{fig_rnef} and Figure~\ref{fig_rnef3} show the posterior percentiles of replicates random effects, their variances, and their correlations, organized by treatment factor combinations and replicates.

\end{document}